\documentclass[twocolumn,apj,twocolappendix]{openjournal}

\usepackage{graphicx}	
\usepackage{amsmath}	
\usepackage{tipa}       
\usepackage{textcomp}
\usepackage{accents}

\usepackage{lastpage}
\usepackage[T1]{fontenc}
\usepackage{newtxtext,newtxmath}

\usepackage{xcolor}
\usepackage{textgreek}
\usepackage[utf8]{inputenc}
\usepackage[english]{babel}

\usepackage{hyperref}
\hypersetup{
    unicode, 
    colorlinks=true,
    linkcolor=linkcolor,
    citecolor=linkcolor,
    filecolor=linkcolor,
    urlcolor=linkcolor,
}
\usepackage{color,colortbl}
\definecolor{linkcolor}{rgb}{0.0,0.3,0.5}
\usepackage{tensind}
\tensordelimiter{?}
\DeclareGraphicsExtensions{.bmp,.png,.jpg,.pdf}
\usepackage{verbatim}
\usepackage[normalem]{ulem}
\usepackage{orcidlink}
\usepackage{soul}
\usepackage{subcaption}

\graphicspath{ {./figs/} }

\newcommand{\sfemol}{$\text{SFE}_{\text{mol}}$}
\newcommand{\sfedense}{$\text{SFE}_{\text{dense}}$}
\newcommand{\sigmadense}{$\Sigma_{\text{dense}}$}
\newcommand{\sigmamol}{$\Sigma_{\text{mol}}$}
\newcommand{\sigmasfr}{$\Sigma_{\text{SFR}}$}
\newcommand{\fdense}{$f_{\text{dense}}$}

\newcommand{\ihcn}{$I_{\text{HCN}}$}
\newcommand{\ihco}{$I_{\text{HCO}^{+}}$}
\newcommand{\ihnc}{$I_{\text{HNC}}$}
\newcommand{\icn}{$I_{\text{CN}}$}
\newcommand{\ico}{$I_{\text{CO}}$}
\newcommand{\icont}{$I_{93 \ \text{GHz}}$}
\newcommand{\alphaco}{$\alpha_{\text{CO}}$}
\newcommand{\alphahcn}{$\alpha_{\text{HCN}}$}

\begin{document}
\title{ALMA reveals 200 pc-scale variations in the dense gas fraction and dense gas star formation efficiency of NGC 1365}

\author{Blake Ledger$^{1}$\orcidlink{0000-0003-4577-8644},
Vreda Kensy$^{1}$,
Sara L. Ellison$^{1}$\orcidlink{0000-0002-1768-1899},
Christine D. Wilson$^{2}$\orcidlink{0000-0001-5817-0991},
Sophia Stuber$^{3}$\orcidlink{0000-0002-9333-387X},
Mallory Thorp$^{4}$\orcidlink{0000-0003-0080-8547},
Toshiki Saito$^{5,6}$\orcidlink{0000-0002-2501-9328},
Ashley Bemis$^{7}$\orcidlink{0000-0003-0618-8473}, and
Osvald Klimi$^{8}$}
\email{blake.ledger@hotmail.com}
\affiliation{$^{1}$ Department of Physics and Astronomy, University of Victoria, 3800 Finnerty Road, Victoria, BC V8P 5C2, Canada}
\affiliation{$^{2}$ Department of Physics \& Astronomy, McMaster University, Hamilton, Ontario L8S 4M1 Canada}
\affiliation{$^{3}$ Max Planck Institute for Radio Astronomy, Auf dem H\"ugel 69, 53121 Bonn, Germany}
\affiliation{$^{4}$Indiana University, 727 East 3rd St. Swain West 318, Bloomington, IN 47405-7105, USA}
\affiliation{$^{5}$Faculty of Global Interdisciplinary Science and Innovation, Shizuoka University, 836 Ohya, Suruga-ku, Shizuoka 422-8529, Japan}
\affiliation{$^{6}$National Astronomical Observatory of Japan, 2-21-1 Osawa, Mitaka, Tokyo, 181-8588, Japan}
\affiliation{$^{7}$Synex Medical, Toronto, ON, Canada}
\affiliation{$^{8}$Jodrell Bank Center for Astrophysics, Department of Physics \& Astronomy, University of Manchester, Oxford Road, Manchester M13 9Pl, UK}

\begin{abstract}
    We investigate whether the dense gas fraction (\fdense) or the star formation efficiency of dense molecular gas (\sfedense) is the primary driver of the enhanced star formation rate (SFR) found in pockets along the circumnuclear ring of a nearby luminous infrared galaxy, NGC 1365. We use $200$ pc resolution observations from the Atacama Large Millimeter/Submillimeter Array of four tracers of dense molecular gas, HCN $(1-0)$, HCO$^{+}$ $(1-0)$, HNC $(1-0)$, and CN $(1-0)$, one tracer of bulk molecular gas, CO $(1-0)$, and a tracer of SFR, the $93$ GHz radio continuum. We obtain the surface densities of molecular gas (\sigmamol), dense molecular gas (\sigmadense), and SFR (\sigmasfr), and combine them to measure \fdense=\sigmadense/\sigmamol \ and \sfedense=\sigmasfr/\sigmadense. We find strong variations in both \fdense \ and \sfedense \ in the centre of NGC 1365, overlapping with significant peaks in \sigmasfr \ along the circumnuclear ring. We conclude that both increased \fdense \ and \sfedense \ may contribute to enhanced star formation. We find that we miss key information regarding the peak enhancements of \fdense \ and \sfedense \ when we degrade the $200$ pc data to $800$ pc resolution; with only $800$ pc resolution, we underestimate peak \fdense \ and \sfedense \ variations by factors of $1.8$ and $2$, respectively. Lastly, we compare the additional dense gas tracers with HCN to gain insight into the physical and chemical conditions of the interstellar medium (ISM). The HCO$^{+}$/HCN intensity ratio is smooth within the centre of NGC 1365 and, at these scales, does not allow us to completely separate the ring and active galactic nuclei. We find that the HNC/HCN intensity ratio is mostly smooth and correlates with \sigmadense \ and \sigmasfr, while the CN/HCN intensity ratio varies, anti-correlates with \sigmadense, and has no correlation with \sigmasfr. Together, these results demonstrate that the additional dense gas tracers provide complementary probes of the physical and chemical conditions of the ISM, revealing variations that are not captured by HCN alone.
\end{abstract}


\maketitle

\section{Introduction}
\label{sec:intro}

The contents of the interstellar medium (ISM) and the process of star formation are tightly connected, with stars forming in clouds of molecular gas \citep{Lada2010, Lada2012}. The molecular gas typically exists in gravitationally bound, thin, rotating discs for star-forming galaxies (see e.g. \citealt{Leroy2013}). Dense pockets of gas within the ISM preferentially collapse to form stars \citep{Lada1991, Shimajiri2017}, and the subsequent star formation injects energy back into the ISM as massive O and B stars produce ultra-violet (UV) photons that irradiate the gas and dust (see the reviews by \citealt{Mckee2007} and \citealt{Wolfire2022}). Therefore, understanding the processes that control how gas converts into stars, and how they may deviate within galaxies and across galaxy populations, is essential for our broader understanding of the process of star formation \citep{Schinnerer2024}.

Empirical observations have long found a relation between global molecular gas mass and star formation rate (SFR), known as the Kennicutt-Schmidt relation \citep{Schmidt1959, Kennicutt1998, Tacconi2013, DeLosReyes2019, Kennicutt2021}. This relation extends to resolved scales between molecular gas surface density (\sigmamol; often traced by carbon monoxide, CO) and star formation rate surface density (\sigmasfr; e.g. \citealt{Bigiel2008, Leroy2008, Schruba2011, Lin2019}). While \sigmamol \ and \sigmasfr \ are correlated, significant variations in their relation exist from galaxy-to-galaxy and within galaxies themselves (e.g. \citealt{Bolatto2017, Utomo2017, DeLosReyes2019, Wilson2019, Kennicutt2021, Ellison2021a, Saintonge2022}). An even tighter correlation exists between the global dense molecular gas mass (commonly traced by hydrogen cyanide, HCN) and SFR \citep{Gao2004, Jimenez2019, Neumann2025}. Variations are also observed in the relation between dense gas surface density (\sigmadense) and \sigmasfr \ on kpc scales (e.g. \citealt{Bigiel2015, Usero2015, Gallagher2018, Bemis2019}).

Early observations suggested that the fraction of molecular gas above a certain density threshold (typically $n_{\text{H}_{2}}\gtrsim10^{4}$ cm$^{-3}$) is fixed and stars are more likely to form in regions of higher dense gas mass \citep{Gao2004, Wu2005}. More recent observations suggest that the dense gas fraction (\fdense=\sigmadense/\sigmamol) may also vary and is strongly dependent on the location in the gas disc \citep{Usero2015, Jimenez2019}. In addition, star formation is tied closely with the efficiency by which the dense gas converts into stars (\sfedense=\sigmasfr/\sigmadense). Variations are also observed in \sfedense \ \citep{Bigiel2015}, mostly due to gas density and location in the disc \citep{Gallagher2018}. In contrast, \citet{Shimajiri2017} conclude that \sfedense \ is quasi-universal on a wide range of scales from a few pc to many kpc. There is still no clear consensus on which of these two factors, \fdense \ or \sfedense, plays a more important role in the star formation process, particularly on the resolved scales of individual or ensembles of molecular clouds (of order a few hundred pc). 

To study the variations in \fdense \ and \sfedense, ideal target galaxies are those with ongoing star formation and high molecular gas surface densities (to gain observational access to the dense gas phase of the ISM). In addition, galaxies with energetic internal processes, including starbursts and active galactic nuclei (AGN), offer further insight into the complex interplay between the ISM and feedback processes. Some of the best candidate galaxies to study are therefore Ultra-Luminous and Luminous Infrared Galaxies (U/LIRGs; \citealt{Lonsdale2006, Perez2021}), which are known to have high gas surface densities and large fractions of dense molecular gas \citep{Solomon1992, Curran2000, Gao2004, Pearson2016, Privon2017, Sliwa2017, Oteo2017}. U/LIRGs are usually galaxy mergers, have high SFRs and/or starbursts, and often host AGN \citep{Sanders2003, Armus2009}. Indeed, on global scales \sfedense \ is found to be higher in U/LIRGs compared to some normal galaxies \citep{Gracia2008}, demonstrating the utility of these galaxies as a test bed for understanding the drivers of star formation.

In this paper, we offer key insights into the interplay between \fdense \ and \sfedense \ in a high-resolution case study of one particular nearby LIRG, NGC 1365. We present new observations conducted with the Atacama Large Millimeter/Submillimeter Array (ALMA) of three tracers of dense molecular gas, HCN $(1-0)$, HCO$^{+} \ (1-0)$, and HNC $(1-0)$, and one tracer of star formation rate, the $93$ GHz radio continuum, alongside archival ALMA observations of bulk gas, CO $(1-0)$, and dense molecular gas, CN $(1-0)$. Our observations are all matched at $200$ pc resolution, offering new information on highly resolved scales that are only accessible by ALMA. We convert the CO and HCN line and the $93$ GHz continuum emission into the physical quantities of \sigmamol, \sigmadense, and \sigmasfr, respectively, using standard conversion factors. We combine these three quantities to measure dense gas fraction (\fdense), molecular gas star formation efficiency (\sfemol=\sigmasfr/\sigmamol), and dense molecular gas star formation efficiency (\sfedense). We explore the drivers of any observed variations of these variables in NGC 1365.

In addition, we compare the line emission from the additional dense gas tracers, HCO$^{+}$, HNC, and CN, with HCN to further probe the physical and chemical properties of the molecular ISM in this galaxy. For example, early works used the HCO$^{+}$/HCN intensity ratio to characterize starburst and AGN regions (e.g. \citealt{Kohno2005, Imanishi2007, Imanishi2009, Imanishi2016b, Gracia2008}), whereas the HNC/HCN intensity ratio has been used as a probe of ISM temperature \citep{Hacar2020} and UV field strength \citep{Harada2024}. The CN/HCN intensity ratio has been shown to be nearly constant in U/LIRGs, proving CN to be an additional tracer of dense molecular gas \citep{Wilson2023}.

This paper is structured as follows. Section \ref{sec:methods} describes the target galaxy NGC 1365, the collection of ALMA observations, and the data reduction and analysis. In Section \ref{sec:results}, we present our results comparing \fdense \ and \sfedense \ broadly in NGC 1365, as well as within individual regions. In Section \ref{sec:hco_hnc}, we compare different combinations of emission line ratios for the four dense gas tracers HCN, HCO$^{+}$, HNC, and CN. We discuss our results in Section \ref{sec:discussion} and summarize our findings in Section \ref{sec:conclusion}. Throughout this paper, we adopt a cosmology in which $H_{0}=70$ km s$^{-1}$ Mpc$^{-1}$, $\Omega_{M}=0.3$, and $\Omega_{\Lambda}=0.7$.

\begin{figure*}
    \centering
    \includegraphics[width=0.98\linewidth]{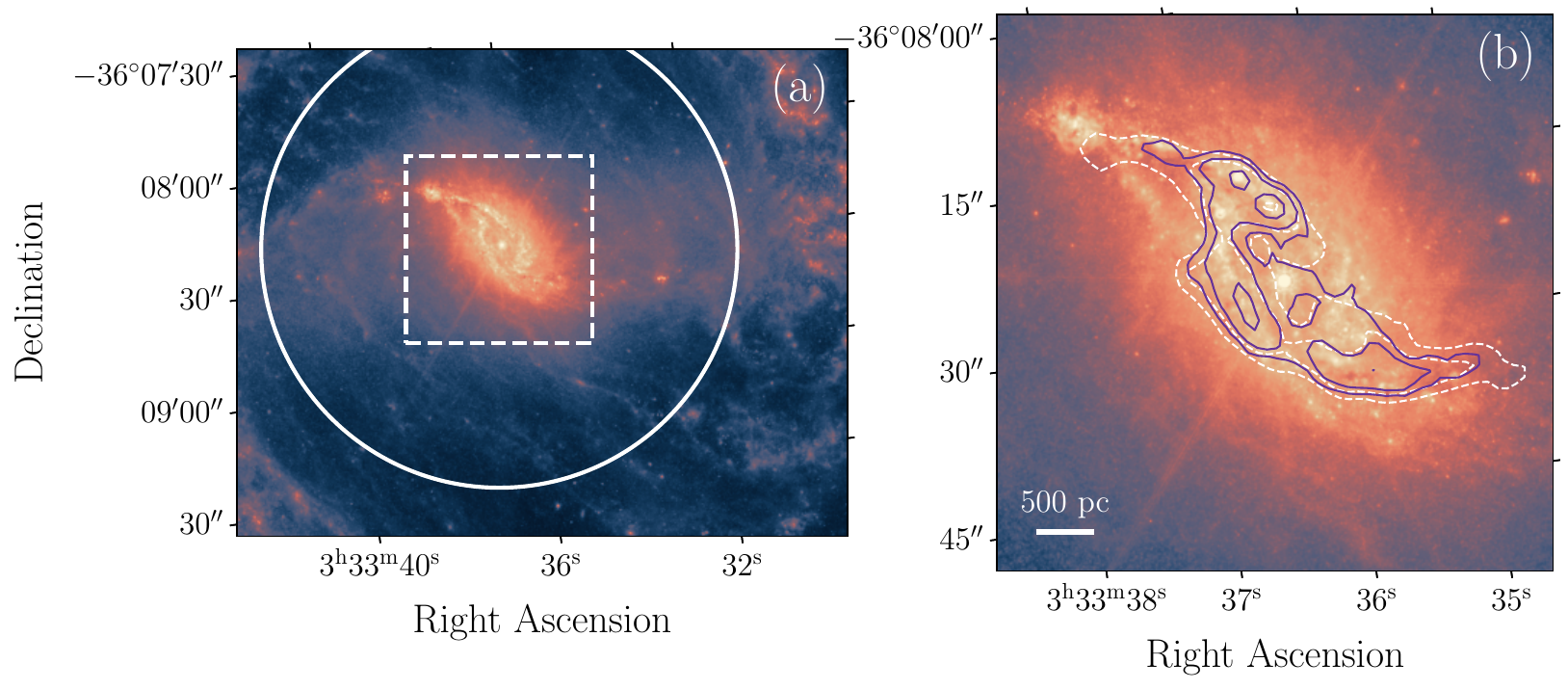}
    \caption{A composite image of NGC 1365 using multi-band photometry from \textit{JWST} (bands F300M, F335M, F360M, F770M, F1000W, F1130W, and F2100W) and \textit{HST} (bands F275W, F336W, F438W, F555W, and F814W), generously provided by J. DePasquale and J. Lee (see also \citealt{Lee2023}). The orange colour represents the pervasive gas and dust in the centre and on the circumnuclear ring of this galaxy. The bright orange centre of the circumnuclear ring, with diffraction spikes, shows the position of the AGN. (a) The white circle shows the FoV of the new ALMA observations presented in this work ($\sim160$ arcseconds in diametre after combining the 7m and 12m data). The white dashed square indicates the extent of panel (b) ($50.41$ arcsec $\times \ 50.41$ arcsec; $4.79$ kpc $\times \ 4.79$ kpc). (b) The white dashed and purple solid lines provide the $3, 5, \rm{and} \ 10 \ \sigma$ contours for the CO $(1-0)$ and HCN $(1-0)$ line emission used in our work, respectively.}
    \label{fig:ngc1365}
\end{figure*}

\section{Target, Observations, and Data Processing}
\label{sec:methods}

\subsection{NGC 1365}
\label{subsec:ngc1365}

In this study, we target one particular LIRG, NGC 1365 ($L_{\rm{IR}}\approx10^{11} \ L_{\odot}$; \citealt{Sanders2003}). NGC 1365 is a nearby ($D\approx19.57$ Mpc; \citealt{Anand2021}), grand-design spiral galaxy with $\log(M_{\star}/M_{\odot})=11.0$ \citep{Leroy2021b}, a large-scale stellar bar approximately $17.6$ kpc ($\sim1.4 \ R_{e}$) in diameter \citep{Sextl2024}, and a modest inclination angle of $i\approx55^{\circ}$ \citep{Lang2020}. The bar structure drives molecular gas inflows toward the centre of NGC 1365, where the galaxy has a massive starbursting circumnuclear ring with an average SFR of $\sim5 \ M_{\odot}$ yr$^{-1}$ and a molecular gas reservoir equivalent to $\sim10^{10} \ M_{\odot}$ (as traced by CO $(2-1)$; \citealt{Schinnerer2023}). Dense molecular gas has been detected via HCN $(1-0)$ at $\sim2$ kpc scales in this galaxy \citep{Neumann2023, Neumann2025}, and pockets of star formation and young massive clusters have been observed along the circumnuclear ring in abundance \citep{Sakamoto2007, Galliano2008, Galliano2012, Elmegreen2009, Schinnerer2023, Liu2023}. Together, these properties make NGC 1365 a standout candidate to study resolved variations in\fdense \ and \sfedense.

In addition, NGC 1365 has a Seyfert 1.8 nucleus \citep{Veron2006} and an AGN luminosity of $L_{\rm{bol}}\sim2\times10^{43}$ erg s$^{-1}$ \citep{Venturi2018}. Many kinematic surveys have probed the strong AGN outflows and stellar winds in this galaxy (e.g. \citealt{Fazeli2019, Gao2021, Schinnerer2023}), and \citet{Stuber2021} find a molecular gas outflow with a rate of $\sim1.3 \ M_{\odot}$ yr$^{-1}$. The large biconical outflow is oriented in the north-west to south-east direction, with the south-east direction of the outflow blue-shifted toward the observer (see \citealt{Gao2021} for a schematic representation). NGC 1365 also benefits from an abundance of multi-wavelength data covering the (sub-)millimeter, infrared (IR), optical, and X-ray regimes (see e.g. \citealt{Wang2009, Venturi2018, Fazeli2019, Emsellem2022, Lee2023} and references therein). For a comprehensive review of the early studies of NGC 1365, we refer the reader to \citet{Lindblad1999}.

Figure \ref{fig:ngc1365}a shows a multi-wavelength composite image using data from the \textit{James Webb Space Telescope} (\textit{JWST}) and the \textit{Hubble Space Telescope} (\textit{HST}) of the central region of NGC 1365 \citep{Lee2023}. The orange colour shows the gas and dust that make up part of the circumnuclear ring of this galaxy\footnote{The specific bands included in the composite image are: F400M, F335M, F360M, F770W, F1000W, F1130W, and F2100W from \textit{JWST}; F275W, F336W, F438W, F555W, and F814W from \textit{HST}. See also the image press release at https://science.nasa.gov/asset/webb/webb-and-hubbles-views-of-spiral-galaxy-ngc-1365/.}. The spiral arms may be seen at the right edge or just outside the left extent of the image, connecting the bar ends with the ring in the middle. The overlaid white circle shows the field-of-view (FoV) of the new ALMA observations, roughly $\sim160$ arcsec in diameter ($\sim15.2$ kpc or $\sim1.2 \ R_{e}$ for NGC 1365). The white dashed square shows a  $50.41$ arcsec $\times \ 50.41$ arcsec ($4.79$ kpc $\times \ 4.79$ kpc) region that highlights the circumnuclear ring of NGC 1365.

\subsection{Data calibration and imaging}
\label{subsec:imaging}

We present new Cycle 11 ALMA observations of NGC 1365 from project code 2024.1.00317.S (PI: B. Ledger). These Band 3 observations simultaneously target the HCN $(1-0)$ ($\nu_{\rm{rest}}=88.6316$ GHz), HCO$^{+}$ $(1-0)$ ($\nu_{\rm{rest}}= 89.1885$ GHz), and HNC $(1-0)$ ($\nu_{\rm{rest}}=90.6636$ GHz) lines in the same or adjacent spectral windows using the ALMA 12m array and the Atacama Compact Array (ACA) 7m array. In addition, observations cover the $\sim93$ GHz radio continuum. The observations were taken as a mosaic to cover the full circumnuclear disc of NGC 1365. We calibrate the ALMA data using the script provided by the observatory and the appropriate \textsc{Common Astronomy Software Applications} (\textsc{CASA}; \citealt{McMullin2007, CASA2022}) version $6.6.1.17$.

We combine the 12m and 7m data and perform a first-order polynomial continuum subtraction in the \textit{uv}-plane using \textsc{uvcontsub}. We image the spectral lines using the \textsc{CASA} task \textsc{tclean} with the \textsc{hogbom} deconvolver and Brigg's weighting \citep{Briggs1995} with $\textsc{robust}=0.5$. We use a multi-scale clean at $0$, $5$, and $10$ arcsec scales and fixed channel widths of $20$ km s$^{-1}$ (the native spectral resolution of the observations is $\sim6.4$ km s$^{-1}$). We generate the clean mask using \textsc{auto-multithresh} with the default parameters for combined 7m and 12m data. The typical root-mean-square (RMS) noise in the resulting data cubes is of order $0.77$ mJy beam$^{-1}$, and the final images have an angular resolution of $2.05$ arcsec $\times \ 1.77$ arcsec. The process is nearly identical to image the $93$ GHz radio continuum data, but we use \textsc{specmode}=\textsc{mfs} in \textsc{tclean}. 

We utilize archival 12m ALMA data for the CO $(1-0)$ ($\nu_{\rm{rest}}=115.2712$ GHz) and CN $(1-0)$ ($\nu_{\rm{rest}}=113.491$ GHz) lines from project code 2015.1.01135.S, as presented in \citet{Ledger2024}. The data are calibrated with the provided scripts from ALMA, continuum subtracted, and imaged using the PHANGS-ALMA pipeline v3 \citep{Leroy2021b}. The resulting images have a resolution of $1.95$ arcsec $\times \ 1.95$ arcsec and an RMS noise of $4.7$ mJy beam$^{-1}$. We refer the reader to \citet{Ledger2024} for additional details.

Due to the set up of the spectral windows in project 2015.1.01135.S, only the brightest of the two CN $(1-0)$ hyperfine groupings (CN $N=1-0, \ J=3/2-1/2$) is covered and observed. The addition of the fainter hyperfine grouping (CN $N=1-0, \ J=1/2-1/2$) would provide information on the optical depth of CN \citep{Tang2019, Ledger2024}, with a line ratio of two between the hyperfine groupings implying optically thin emission for both lines. CN $(1-0)$ is typically observed to be optically thin, such as in the starburst NGC 253 \citep{Meier2015} and the W49 molecular cloud \citep{Barnes2020}, and \citet{Ledger2024} find that CN $(1-0)$ is primarily optically thin in LIRGs. In this work, our data cover only the brighter CN hyperfine grouping and we assume that the line is optically thin in NGC 1365.

\begin{figure*}
    \centering
    \includegraphics[width=0.98\linewidth]{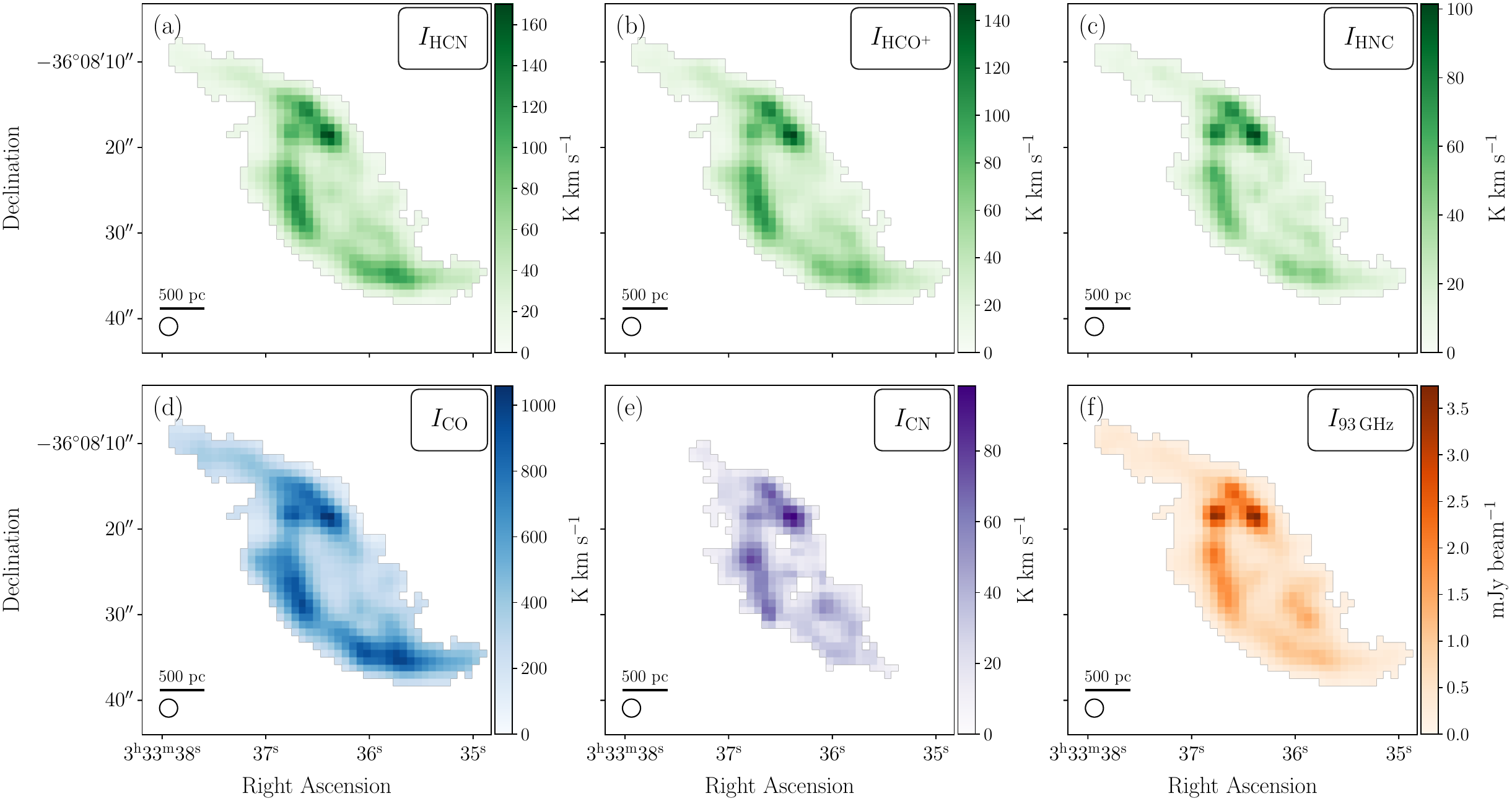}
    \caption{The integrated intensity (moment 0) maps used in this work. Top row: new ALMA maps in green of (a) \ihcn, (b) \ihco, and (c) \ihnc \ in units of K km s$^{-1}$. Bottom row: archival ALMA maps of (d) \ico \ in blue and (e) \icn \ in purple, in units of K km s$^{-1}$, and (f) a new ALMA map in orange of the $93$ GHz radio continuum (\icont) in units of mJy beam$^{-1}$. All maps have the same $2.108$ arcsec resolution ($\sim200$ pc), shown by the circle in the bottom left corner, and a matched pixel grid with $\sim80$ pc pixels (Section \ref{subsec:products}). In addition, we show a scale bar of $500$ pc.}
    \label{fig:moment0}
\end{figure*}

\subsection{Data products}
\label{subsec:products}

We match the angular resolution of all emission lines to a common beam size of $2.108$ arcsec using \textsc{imsmooth}. At the distance of NGC 1365, $2.108$ arcsec corresponds to $\sim 200$ pc resolution. In addition, we use \textsc{imregrid} to match the pixel grids after Nyquist-sampling the beam by $\sim2.5$ pixels across. The subsequent individual pixels are $0.842$ arcsec across, which corresponds to $\sim 80$ pc. 

We create integrated intensity (moment 0) maps for each of the emission lines using the masking approach described in \cite{Sun2018, Sun2020}. Briefly, this method generates three-dimensional noise cubes that are used to estimate the RMS noise ($\sigma_{\rm{RMS}}$), and an initial signal mask is defined by selecting emission above a signal-to-noise (S/N) threshold of $\geq4$ in adjacent channels. The signal mask is then spatially expanded to include lower-significance emission down to S/N $\geq2$, allowing for the recovery of real and extended, low-level structure. The resulting moment 0 maps are converted from Jy beam$^{-1}$ to K km s$^{-1}$ and corrected for the primary beam. Figure \ref{fig:moment0} shows the moment 0 maps for \ihcn, \ihco, \ihnc, \ico, and \icn \ in units of K km s$^{-1}$, as well as \icont \ in units of mJy beam$^{-1}$.

We obtain uncertainty maps for each of the spectral lines using the standard equation, $\sigma_{\rm{unc}}=\sigma_{\rm{RMS}}\times\sqrt{{N_{\rm{chan}}}}\times \Delta V$, where $\sigma_{\rm{unc}}$ is the uncertainty in a given pixel, $N_{\rm{chan}}$ is the number of channels with emission for that pixel, and $\Delta V$ is the width of each channel ($20$ km s$^{-1}$). It is standard to apply an additional calibration uncertainty of $\sim5$\% for Band 3 ALMA observations\footnote{The absolute flux calibration accuracy of ALMA Band 3 observations is approximately $5$\% (ALMA Technical Handbook, Sections 10.2.5 and 10.4.7; \citealt{Cortes2025}).}. We add the flux uncertainty in quadrature with $\sigma_{\rm{pix}}$ to obtain the final uncertainty values.

Finally, we create an additional set of data products for each of the emission lines and continuum that are smoothed to $8.42$ arcsec ($\sim800$ pc) resolution using \textsc{imsmooth} and also Nyquist-sampled and regridded with $\sim2.5$ pixels across the beam. We compare these $800$ pc resolution data products to our $200$ pc products and investigate the prevalence of variations in \fdense \ and \sfedense \ at different resolution scales in Section \ref{subsec:fraction_and_SFE}.

\begin{figure*}
    \centering
    \includegraphics[width=0.98\linewidth]{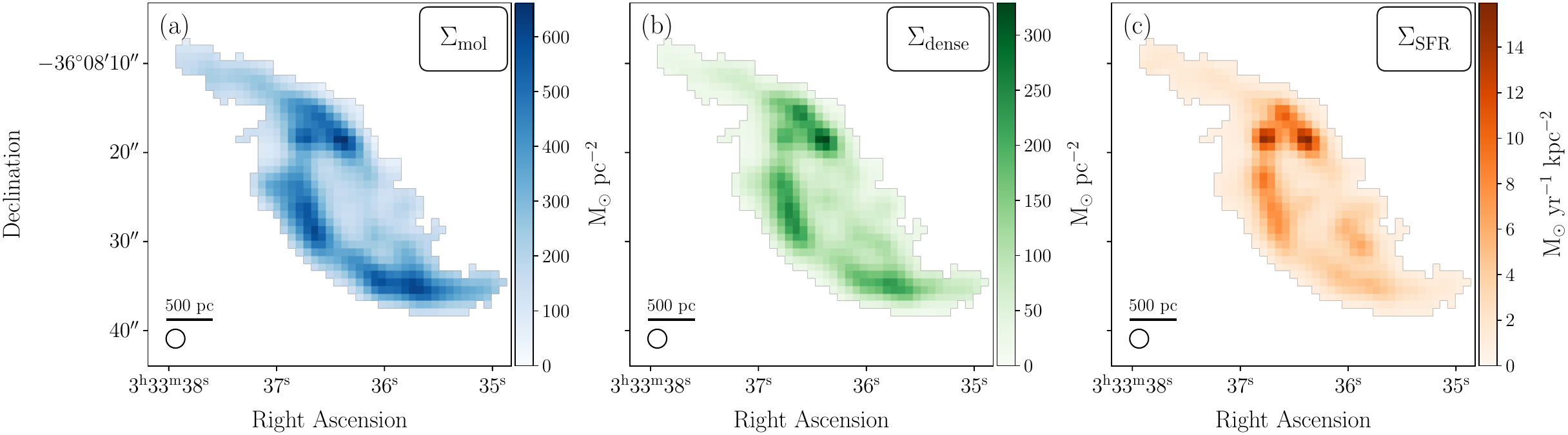}
    \caption{Surface density maps of the physical quantities (a) \sigmamol, (b) \sigmadense, and (c)\sigmasfr. We apply conversion factors to \ico, \ihcn, and \icont \ from Figure \ref{fig:moment0} (as described in Section \ref{subsec:phys_quant}) to produce these maps, and all surface densities have been inclination-corrected by a factor of cos($i$), where $i=55^{\circ}$ \citep{Lang2020}. \sigmamol \ and \sigmadense \ have units of $M_{\odot}$ pc$^{-2}$, whereas \sigmasfr \ has units of $M_{\odot}$ yr$^{-1}$ kpc$^{-2}$. The circle in the bottom left corner denotes the matched angular resolution of $2.108$ arcsec ($\sim200$ pc), and we show a scale bar of $500$ pc.}
    \label{fig:surface_densities}
\end{figure*}

\subsection{Conversion factors and physical quantities}
\label{subsec:phys_quant}

Canonically, the CO $(1-0)$ line has been used as one of the tracers of the amount of bulk molecular gas within a galaxy. The CO line intensity, \ico, is converted to \sigmamol \ using the \alphaco \ conversion factor (\sigmamol $\ =$ \alphaco\ico; see e.g. \citealt{Bolatto2013}). In the Milky Way (MW), the usual value for \alphaco \ is $4.36$ $M_{\odot}$ pc$^{-2}$ (K km s$^{-1}$)$^{-1}$, which includes a factor of $1.36$ for Helium. However, it has been shown that the conversion factor is lower in U/LIRGs due to the turbulent line widths and high gas surface densities (e.g. \citealt{Downes1998, He2024}), similar to the ISM conditions in the centres of disc galaxies (e.g. \citealt{Sandstrom2013}). \alphaco \ is also locally dependent on gas metallicity and the star forming conditions of the ISM (see e.g. \citealt{Bolatto2013, Accurso2017, Chiang2024, Schinnerer2024, Teng2024}). In this work, we use the U/LIRG conversion factor of \alphaco $\ =1.088$ $M_{\odot}$ pc$^{-2}$ (K km s$^{-1}$)$^{-1}$, which includes Helium \citep{Downes1998}, to measure \sigmamol \ from \ico \ in the centre of NGC 1365.

Similarly, HCN $(1-0)$ has been used to trace the amount of dense molecular gas within a galaxy (see e.g. \citealt{Jimenez2023} for a discussion on the effectiveness of HCN as a dense gas tracer), with its high critical density of $n_{\text{crit}}\gtrsim10^6$ cm$^{-3}$ \citep{Shirley2015}. \sigmadense \ can be calculated using the HCN line intensity, \ihcn, and the dense gas conversion factor, \alphahcn. Early studies suggested that \alphahcn $\ \approx10$ $M_{\odot}$ pc$^{-2}$ (K km s$^{-1}$)$^{-1}$ \citep{Gao2004}, which becomes \alphahcn $\ \approx13.6$ after including Helium. However,  \alphahcn \ also shows considerable variation in both observations and simulations \citep{Gracia2008, Vega2008, Garcia2012, Usero2015, Shimajiri2017, Onus2018, Jones2023}. The same physical mechanisms that impact \alphaco \ are expected to impact \alphahcn, and therefore we expect the ratio of \alphahcn/\alphaco \ to be similar between disc galaxies and U/LIRGs (see discussion in \citealt{Bemis2023}). For disc galaxies where \alphahcn $=13.6$ and \alphaco $=4.36$, the ratio is determined to be \alphahcn/\alphaco $\ \approx3.1$. If we maintain this ratio for our target LIRG, we find that, using \alphaco $\ =1.088$, \alphahcn $\ =1.088\times3.1=3.37$. We thus assume a fixed conversion factor of \alphahcn $\ =3.37$ $M_{\odot}$ pc$^{-2}$ (K km s$^{-1}$)$^{-1}$ to measure \sigmadense \ from \ihcn.

Individual conversion factors are less prevalent or non-existent in the literature for the CN $(1-0)$, HCO$^{+}$ $(1-0)$, and HNC $(1-0)$ lines. Therefore, we do not convert \ihco, \ihnc, or \icn \ to individual physical quantities. Instead, in Section \ref{sec:hco_hnc} we investigate variations in the intensity ratios of these molecules with \ihcn.

We convert the $93$ GHz radio continuum to \sigmasfr \ assuming that \icont \ traces free-free emission produced by massive stars within the last $\lesssim10$ Myr \citep{Murphy2011, Kennicutt2012}. We use the following thermal-only equation from \citet{Murphy2011},

\begin{equation}
    \text{SFR} = 4.6\times10^{-28} \ T_{e}^{-0.45} \ \nu^{0.1} \ L_{\nu}
    \label{eqn:sfr}
\end{equation}

\noindent where SFR is the star formation rate in $M_{\odot}$ yr$^{-1}$, $T_{e}$ is the electron temperature in units of $10^{4}$ K (which we assume to be $T_{e}=10^4$ K), $\nu$ is the observed frequency in GHz, and $L_{\nu}$ is the thermal spectral luminosity in units of erg s$^{-1}$ Hz$^{-1}$. We obtain $L_{\nu}$ using \icont \ and convert from SFR to \sigmasfr \ using the pixel area in kpc$^{2}$. We make no correction for contamination from synchrotron emission, which may mean that the SFR is \textit{overestimated} in the centre of NGC 1365 near the AGN. In addition, we make no correction for dust contamination to the $93$ GHz emission, which in some cases may contribute of order $\sim10-15$ per cent in U/LIRGs \citep{Wilson2019}, or up to $\sim40$ per cent in highly obscured dusty nuclei \citep{Sakamoto2017}. To completely characterize the dust contamination, we would require full spectral energy distribution fitting that is beyond the scope of this work. As with synchrotron emission, any dust contamination would result in an \textit{overestimation} of the actual SFR in NGC 1365. We discuss the assumption of no dust and/or synchrotron contamination on our results in Section \ref{subsec:discuss_fdense_sfedense}.

From left to right, Figure \ref{fig:surface_densities} shows the physical quantities \sigmamol, \sigmadense, and \sigmasfr \ after conversion factors have been applied to \ico, \ihcn, and \icont. Each surface density map has been inclination corrected by a factor of $\cos(i)$, where $i=55^{\circ}$ for NGC 1365 \citep{Lang2020}. All three panels clearly highlight the circumnuclear ring in NGC 1365, and specific knots of increased \sigmasfr \ can be seen throughout the disc. Of interest, there does not appear to be a significant increase in any quantity in the centre (see further discussion in Section \ref{subsec:fraction_and_SFE}).

\begin{figure*}
    \captionsetup[subfigure]{labelformat=empty}
    \centering
    \begin{subfigure}{0.98\linewidth}
        \includegraphics[width=\linewidth]{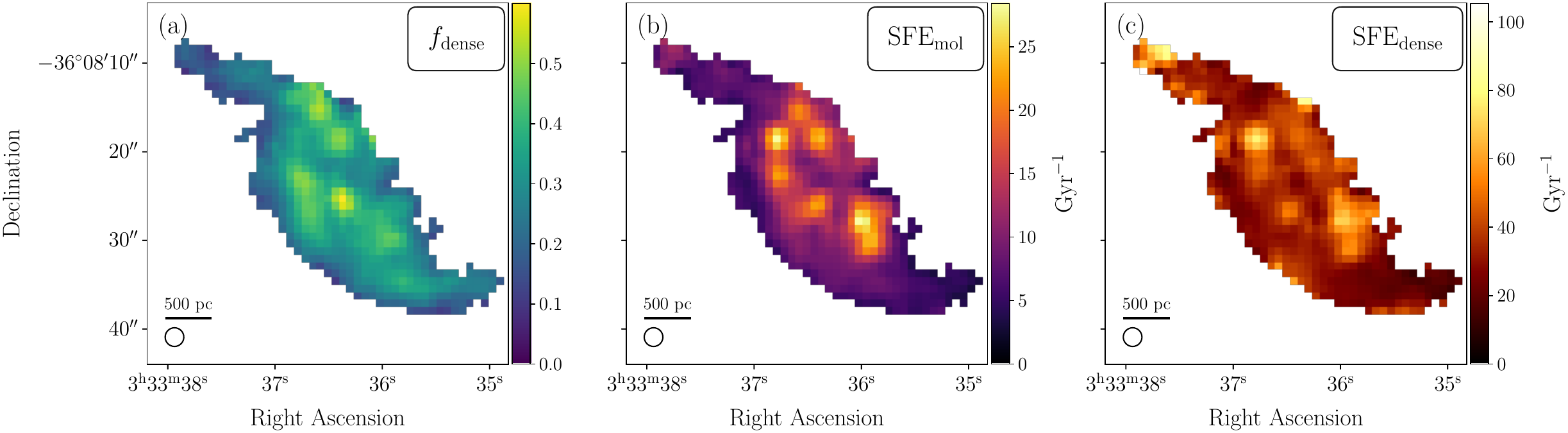}
    \end{subfigure}%
    \begin{subfigure}{0.98\linewidth}
        \includegraphics[width=\linewidth]{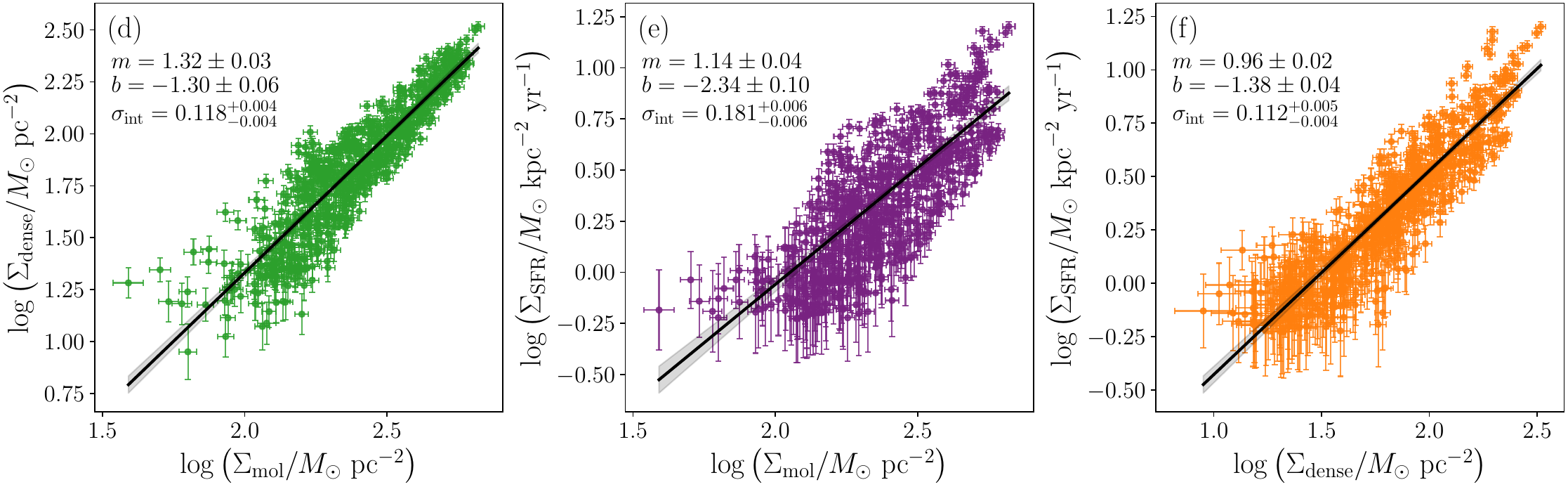}
    \end{subfigure}%
    \caption{There are clear variations in \fdense, \sfemol, and \sfedense \ on $200$ pc scales in NGC 1365. Top: ratio maps of (a) \fdense=\sigmadense/\sigmamol, (b) \sfemol=\sigmasfr/\sigmamol \ (Gyr$^{-1}$), and (c) \sfedense=\sigmasfr/\sigmadense \ (Gyr$^{-1}$), respectively. In the bottom left corner, we show the matched beam size of $2.108$ arcsec and a scale bar of $500$ pc. Bottom: scatter plots for the quantities that go into the three ratios (d) \fdense, (e) \sfemol, and (f) \sfedense, with linear fits from \textsc{Linmix} and the $95^{\rm{th}}$-percentile range of the fits. Error bars indicate uncertainties on \sigmadense, \sigmamol, or \sigmasfr, accordingly. We provide the values for the slope, intercept, and intrinsic scatter of each relation.}
    \label{fig:dense_ratios}
\end{figure*}

\begin{figure*}
    \captionsetup[subfigure]{labelformat=empty}
    \centering
    \begin{subfigure}{0.98\linewidth}
        \includegraphics[width=\linewidth]{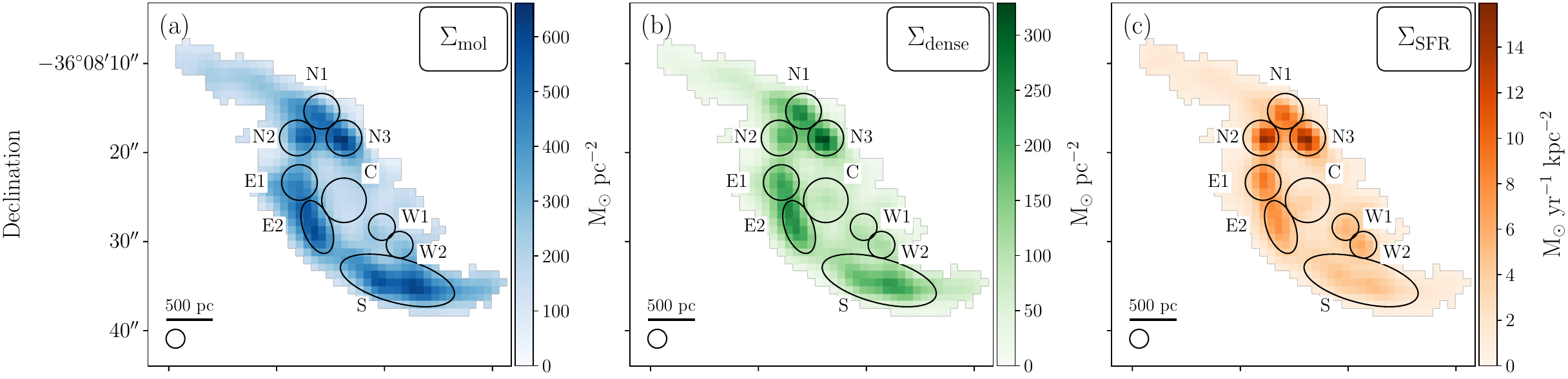}
    \end{subfigure}%
    \begin{subfigure}{0.98\linewidth}
        \includegraphics[width=\linewidth]{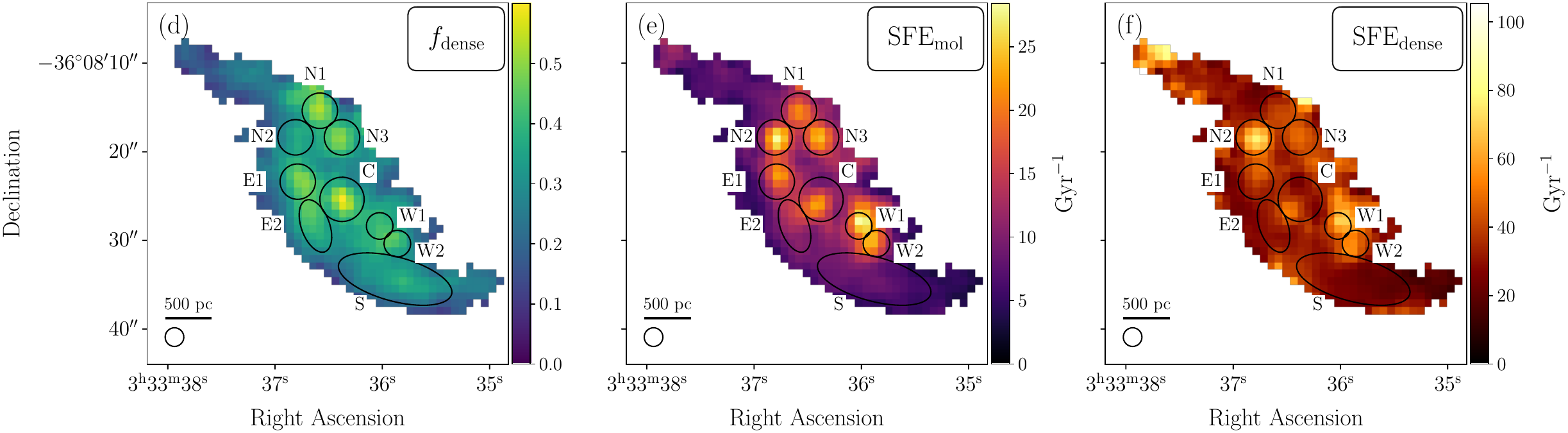}
    \end{subfigure}%
    \caption{We visually identify nine regions within the structure of the \sigmasfr \ map from Figure \ref{fig:surface_densities} and plot them as black apertures on maps of (a) \sigmamol, (b) \sigmadense, (c) \sigmasfr, (d) \fdense, (e) \sfemol, and (f) \sfedense. Descriptions of individual panels and their units can be found in the captions of Figures \ref{fig:surface_densities} and \ref{fig:dense_ratios}. Each of the maps shows the beam size of $2.108$ arcsec in the bottom left corner, along with a scalebar of $500$ pc. Individual regions and their labels are described in Section \ref{subsubsec:region_definition}. We include a tenth region in our analysis, ``Other spaxels'', that contains all spaxels that are not included in any of the other nine regions.}
    \label{fig:regions}
\end{figure*}

\section{Results}
\label{sec:results}

\subsection{\texorpdfstring{$200$ pc-scale observations of dense molecular gas and star formation in NGC 1365}{200 pc-scale observations of dense molecular gas and star formation in NGC 1365}}
\label{subsec:emission}

We present $200$ pc resolution maps of \fdense, \sfemol, and \sfedense \ in NGC 1365 in the top row of Figure \ref{fig:dense_ratios}. Individual panels are created by dividing the physical surface density maps from Figure \ref{fig:surface_densities}. \fdense \ varies between $0.09-0.60$ (fractions of $\ 9-60\%$), with a median value of $0.29$. Both \sfemol \ and \sfedense \ have units of Gyr$^{-1}$ (inverse time units, indicating an efficiency). \sfemol \ varies between $2.8-28.4$ Gyr$^{-1}$ with a median of $9.17$ Gyr$^{-1}$, while \sfedense \ varies between $11.4-105.4$ Gyr$^{-1}$ with a median of $33.18$ Gyr$^{-1}$. Clear variations in all three quantities can be seen in Figure \ref{fig:dense_ratios}, with some structures that are the size of the beam (bottom left corner), indicating that there is likely further substructure that would be identified with even higher resolution observations (see discussion in Section \ref{subsec:discuss_full_galaxy}). Peaks in \fdense \ occur along the circumnuclear ring and in the centre of NGC 1365, at the location of the AGN (see discussion in Section \ref{subsec:discuss_fdense_sfedense}). While both quantities have numerous peaks, \sfemol \ shows a larger percentage variation along the circumnuclear ring than \sfedense.

The bottom row of Figure \ref{fig:dense_ratios} shows the corresponding scatter plots of the quantities that make up \fdense, \sfemol, and \sfedense. Error bars indicate the individual uncertainties on \sigmamol, \sigmadense, or \sigmasfr, propagated from the uncertainty maps described in Section \ref{subsec:products}. In all three panels, fits have been provided using the linear regression code \textsc{Linmix} \citep{Kelly2007, Meyers2018}, and the shaded uncertainties give the $95^{\rm{th}}$-percentile range of valid fits.

Figure \ref{fig:dense_ratios}d compares \sigmamol \ and \sigmadense, both in units of $M_{\odot}$ pc$^{-2}$, with \fdense \ given by the ratio of the \textit{y}- and \textit{x}-axes. \sigmamol \ and \sigmadense \ are clearly strongly correlated, with a superlinear slope of $1.32\pm0.02$, and there is an intrinsic scatter of $0.118^{+0.004}_{-0.004}$ dex in the relation. Figure \ref{fig:dense_ratios}e compares \sigmamol \ ($M_{\odot}$ pc$^{-2}$) and \sigmasfr \ ($M_{\odot}$ kpc$^{-2}$ yr$^{-1}$). There is a significant amount of intrinsic scatter ($0.180^{+0.007}_{-0.006}$ dex) in this relation, with the ratio of the \textit{y}- and \textit{x}-axes giving \sfemol, and deviations from the slightly superlinear fit with slope $1.14\pm0.04$. The variation is highlighted in Figure \ref{fig:dense_ratios}b, with clear pockets of enhanced \sfemol \ along the circumnuclear ring. Finally, Figure \ref{fig:dense_ratios}f compares \sigmadense \ ($M_{\odot}$ pc$^{-2}$) and \sigmasfr \ ($M_{\odot}$ kpc$^{-2}$ yr$^{-1}$). The relation, with the ratio of the \textit{y}- and \textit{x}-axes giving \sfedense, is tighter than that for \sfemol \ in Figure \ref{fig:dense_ratios}e, with less intrinsic scatter ($0.112^{+0.005}_{-0.004}$ dex) indicating less variation in \sfedense \ along the circumnuclear ring. Indeed, there is less variation in the map of \sfedense \ than \sfemol, as well. The nearly linear fit has a slope of $0.96\pm0.02$.

\subsection{\texorpdfstring{Resolved variations in \fdense, \sfemol, and \sfedense }{Resolved variations in fdense, sfemol, and sfedense}}
\label{subsec:fraction_and_SFE}

\subsubsection{Visual identification of independent regions along the circumnuclear ring}
\label{subsubsec:region_definition}

We find significant variation in each of the three physical ratios and there is clear structure in each quantity along the circumnuclear ring of NGC 1365. Next, we further explore the variations by identifying individual regions within and along the circumnuclear ring structure. Our main goal is to understand whether it is the variation in \fdense \ or \sfedense \ that drives variations in star formation within NGC 1365. Therefore, we visually identify individual peak regions of \sigmasfr \ by looking at panel (c) of Figure \ref{fig:surface_densities}.

Within the \sigmasfr \ map, there are clear visual peaks in star formation along the circumnuclear ring. In particular, there are three peaks that are at the northern tip of the ring. We separate the individual northern peaks in \sigmasfr \ into three regions that we denote as N1, N2, and N3. Each region is defined by a circular aperture that is $2\times$ the diameter of the beam.

Next, we look at the eastern arm of the ring. We identify two main peaks and structure in the \sigmasfr \ map . At the north-most edge of the eastern arm, we identify a region with a peak in \sigmasfr, denoted E1, using a circular aperture of $2\times$ the diameter of the beam . Below it, we encapsulate the remainder of the eastern arm within an elliptical region (PA=$-70^{\circ}$) denoted E2. E2 is selected to capture the remaining enhanced \sigmasfr \ portion of the eastern arm of the circumnuclear ring.

\begin{figure*} 
    \centering
    \includegraphics[width=\linewidth]{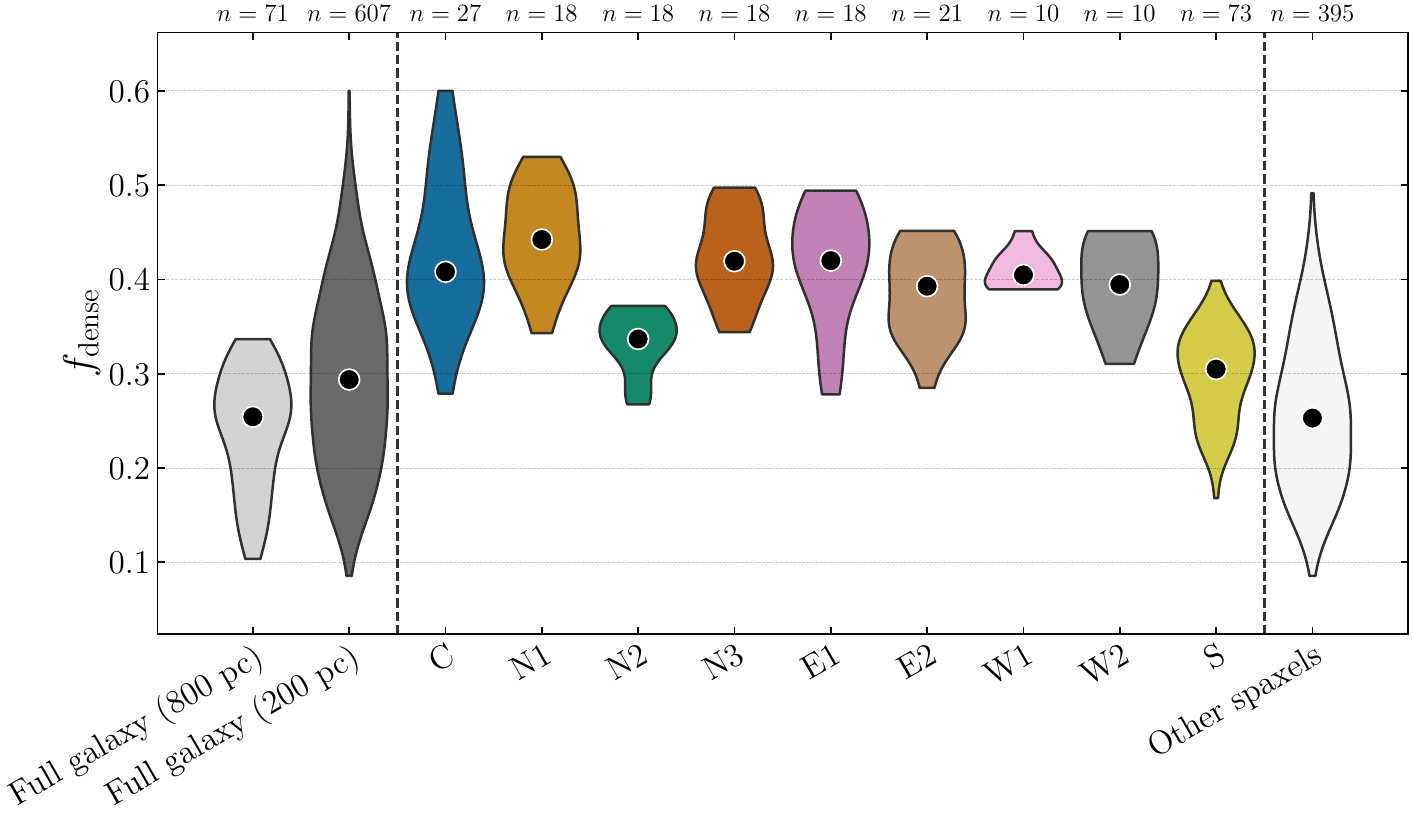}
    \caption{Violin plots showing the variation in \fdense \ for the full galaxy at $200$ pc and $800$ pc resolutions and between nine individual regions visually identified via peaks in \sigmasfr \ in NGC 1365. We include a tenth region, ``Other spaxels'' (rightmost violin), which consists of spaxels that are not included in any of the other nine regions. The number of spaxels within each region is provided along the top of the plot and the regions are identified along the \textit{x}-axis. The black circle with a white outline gives the median value of \fdense \ within that region. The extent of the violin covers the full minimum to maximum range of the data. We note that the pixels, while Nyquist-sampled, are not independent within the beam area. In addition, region C includes the AGN, which may impact the HCN luminosity and thus \fdense \ (discussed in Section \ref{subsec:discuss_fdense_sfedense}).}
    \label{fig:summary_fdense}
\end{figure*}

\begin{figure*}
    \centering
    \includegraphics[width=\linewidth]{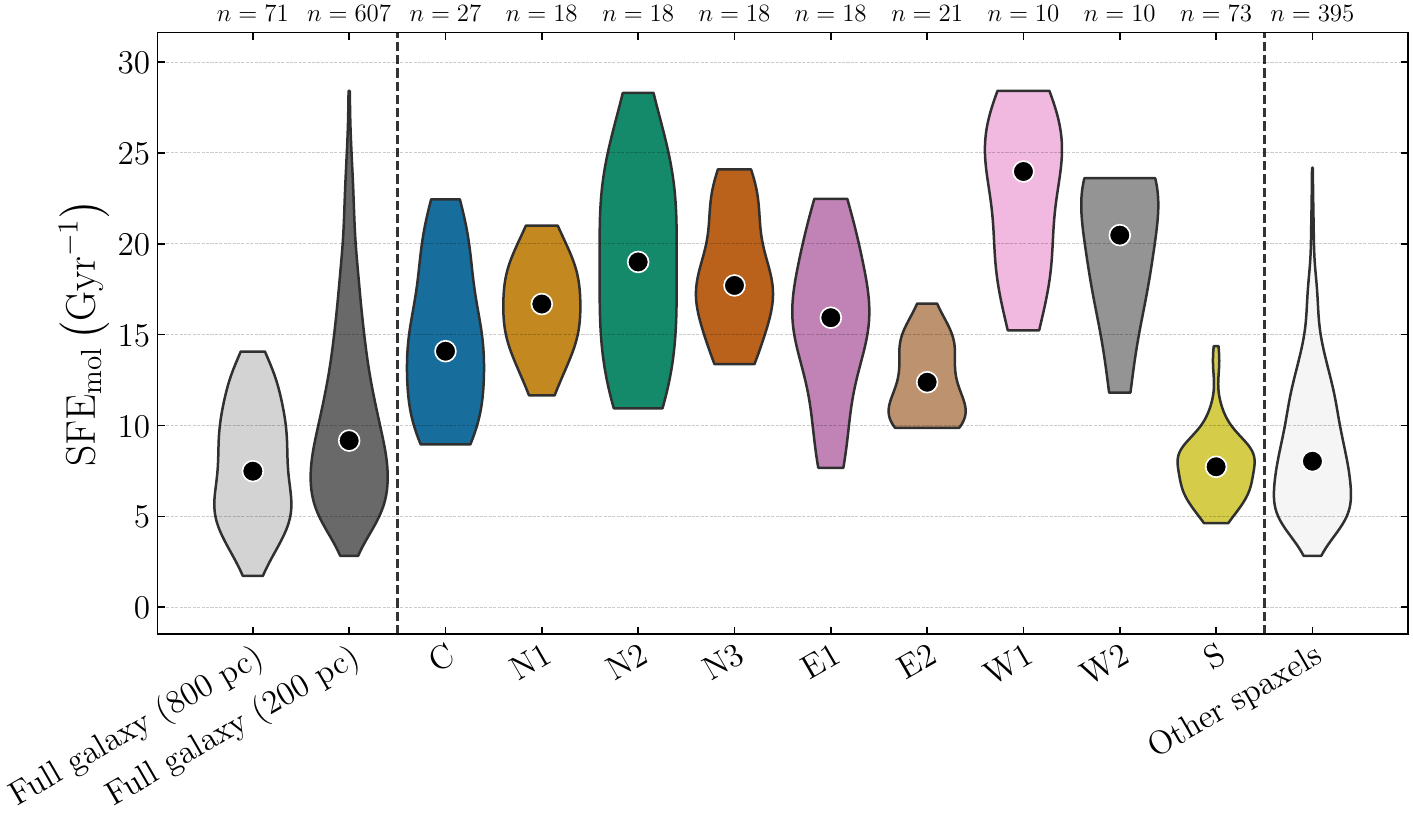}
    \caption{As in Figure \ref{fig:summary_fdense}, but now the violin plots show \sfemol \ (Gyr$^{-1}$). We note that region C includes the AGN, which may result in an \textit{overestimation} of the SFR, and thus \sfemol, in this region (discussed in Section \ref{subsec:discuss_fdense_sfedense}).}
    \label{fig:summary_sfemol}
\end{figure*}

\begin{figure*}
    \centering
    \includegraphics[width=\linewidth]{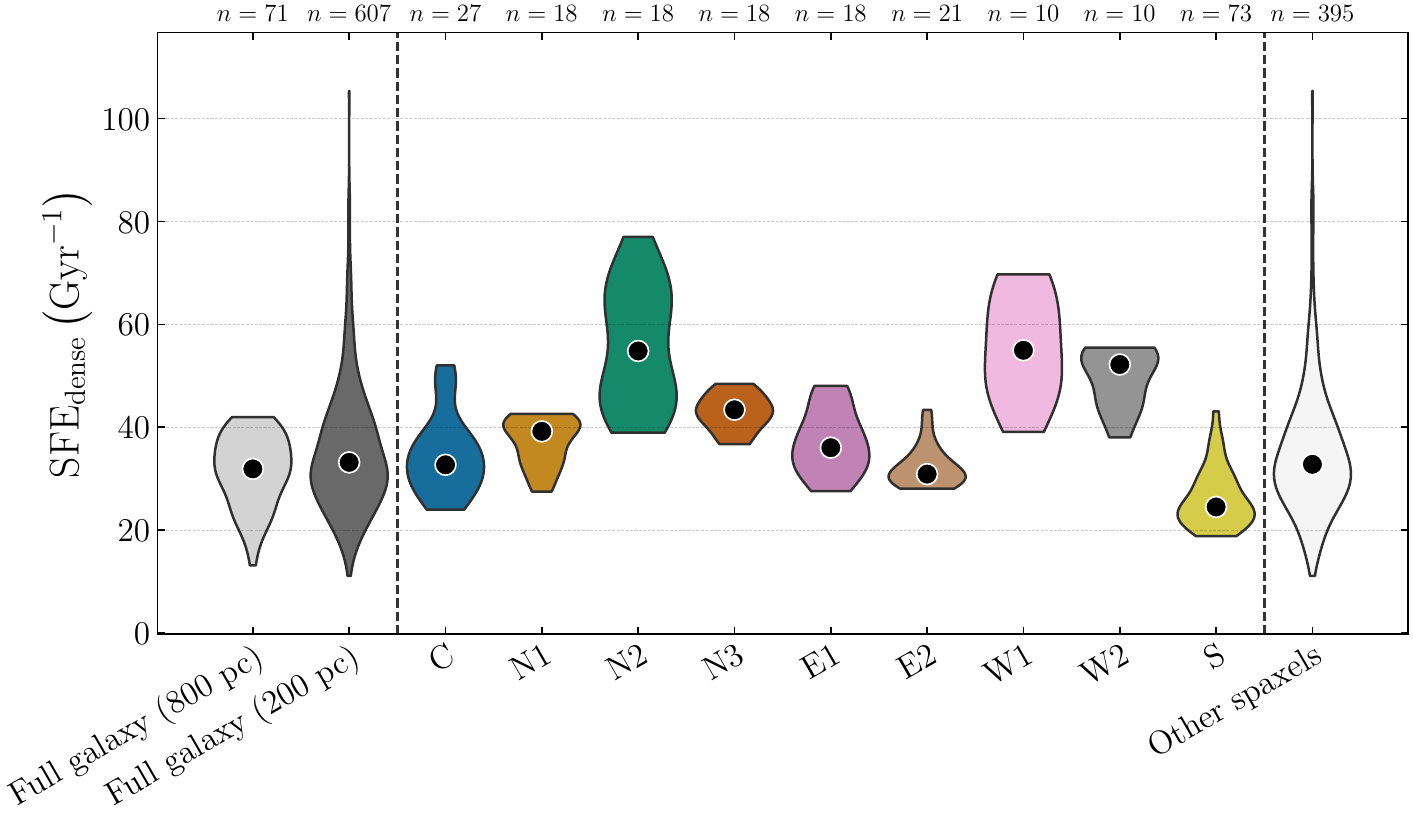}
    \caption{As in Figure \ref{fig:summary_fdense}, but now the violin plots show \sfedense \ (Gyr$^{-1}$). We note that region C includes the AGN, which may result in an \textit{overestimation} of the SFR and affect the HCN luminosity, together impacting \fdense \ (discussed in Section \ref{subsec:discuss_fdense_sfedense}).}
    \label{fig:summary_sfedense}
\end{figure*}

From Figure \ref{fig:surface_densities}, there are two peaks in \sigmasfr \ that appear to be visually distinct and are roughly the size of the beam in the western corner of the circumnuclear ring. We label these two peaks as W1 and W2, respectively, and separate them into individual regions visually centred on the \sigmasfr \ peaks and with apertures equivalent to $1\times$ the diameter of the beam (to ensure that they are distinctly defined regions with no overlap).

We select the southern arm of the circumnuclear ring to be one large elliptical aperture (PA=$-15^{\circ}$), denoted S, that captures the broad enhancement in \sigmasfr. The south portion of the ring does not appear to have any individual, prominent peak. Since NGC 1365 hosts a Seyfert 1.8 nuclei, we also identify a region at the centre of the galaxy (denoted C) with an aperture that is $3\times$ the diameter of the beam. We note that this region does not have a peak in the \sigmasfr \ map, but we highlight it to discuss any impact from the AGN (Section \ref{subsec:discuss_fdense_sfedense}). Finally, we include a region in our analysis that is denoted as ``Other spaxels'' for completeness. This region includes any spaxels that do not fall within one of the other nine identified regions.

In summary, we visually identify nine regions using the \sigmasfr \ map in Figure \ref{fig:surface_densities}c and denote them as N1, N2, N3, E1, E2, W1, W2, S, and C. We include a tenth region in our analysis that is the ``Other spaxels'' not included within these nine regions. Figure \ref{fig:regions} shows the regions plotted as black apertures and labelled on the six individual maps of (a) \sigmamol, (b) \sigmadense, (c) \sigmasfr, (d) \fdense, (e) \sfemol, and (f) \sfedense. These are the same maps that are included in Figures \ref{fig:surface_densities} and \ref{fig:dense_ratios}, with the same units and plot structure. The variations in \fdense, \sfemol, and \sfedense \ are, in most cases, highlighted within many of the visually selected regions.

\vspace{10pt}

\subsubsection{\texorpdfstring{Variations in the scatter and median values of \fdense, \sfemol, and \sfedense }{Variations in the scatter and median values of fdense, sfemol, and sfedense}}
\label{subsubsec:region_scatters}

We produce violin plots, shown in Figures \ref{fig:summary_fdense}, \ref{fig:summary_sfemol}, and \ref{fig:summary_sfedense}, to further investigate the scatter of \fdense, \sfemol, and \sfedense \ in each region. The overall structure of the three figures is identical. The violins are given for the full galaxy data at $200$ pc and $800$ pc resolutions, each of the nine individual regions, and the ``Other spaxels''. The violin plots extend to the minimum and maximum values in each region, and the median value is given as a black circle with white outline. Each region is identified along the \textit{x-}axis, and the number of pixels in each region is given along the top of the figure.

The median \fdense \ is $0.29$ for the full galaxy at $200$ pc and $0.25$ at $800$ pc. At the $200$ pc resolution, we gain access to pockets of higher \fdense \ (larger spread in Figure \ref{fig:summary_fdense}), which drives the median \fdense \ to higher values than for the $800$ pc resolution. All of the regions that we have visually selected based on high \sigmasfr \ have higher \fdense \ compared to the ``Other spaxels''. The median \fdense \ is $\sim0.39-0.44$ in $7/9$ regions, except for in N2 and S where it is $\sim0.3-0.34$, compared to $0.25$ for the ``Other spaxels''.

Figure \ref{fig:summary_sfemol} demonstrates the significant scatter in \sfemol \ for the entire galaxy, at both $200$ and $800$ pc scales, as well as within individual regions. Once again, when we consider the $800$ pc resolution data only, we lose the ability to distinguish the highest \sfemol \ regions from the rest of the spaxels and the median \sfemol \ is higher in the $200$ pc data ($9.17$ Gyr$^{-1}$) compared to the $800$ pc data ($7.49$ Gyr$^{-1}$). The median \sfemol \ is higher in all regions (a range of $\sim12-24$ Gyr$^{-1}$) compared to the ``Other spaxels'' and region S, which have comparable medians \sfemol \ of $\sim8$ Gyr$^{-1}$. 

Finally, Figure \ref{fig:summary_sfedense} shows that the median \sfedense \ is comparable ($\sim32-33$ Gyr$^{-1}$) for the $200$ and $800$ pc full galaxy data. However, we still find that the highest \sfedense \ spaxels seen for the $200$ pc data do not appear in the scatter of the $800$ pc data. The violins in Figure \ref{fig:summary_sfedense} show that \sfedense \ has less scatter within each region compared to what we find in Figure \ref{fig:summary_sfemol}, quantified by larger percentage variations in \sfedense \ than \sfemol. \sfedense \ is also more consistent from region to region. Regions N2, W1, and W2 have the three highest \sfedense \ values, with medians of $\sim52-55$ Gyr$^{-1}$. In addition, the median \sfedense \ is $33.18$ Gyr$^{-1}$ in the full galaxy at $200$ pc, higher compared to the median \sfemol \ of $9.17$ Gyr$^{-1}$.

We summarize the median values and the $16^{\rm{th}}-84^{\rm{th}}$-percentile ranges of \fdense, \sfemol, and \sfedense \ in each individual region in Table \ref{tab:summary_table} in Appendix \ref{ap:region_summary}. In Section \ref{subsec:discuss_fdense_sfedense}, we discuss some potential physical drivers of the variations of these three quantities in NGC 1365. We note that the calculation of any mean with an uncertainty would require the integration of calibration, measurement, and systematic uncertainties, such as variations in the \alphaco \ and \alphahcn \ conversion factors, as well as robustly accounting for correlations between individual pixels within the beam area. A conservative estimate of an uncertainty would be $\sim0.15$ dex.

\vspace{30pt}

\section{Additional line ratios provide physical and chemical conditions of the ISM}
\label{sec:hco_hnc}

\begin{figure*}
    \captionsetup[subfigure]{labelformat=empty}
    \centering
    \begin{subfigure}{0.98\linewidth}
        \includegraphics[width=\linewidth]{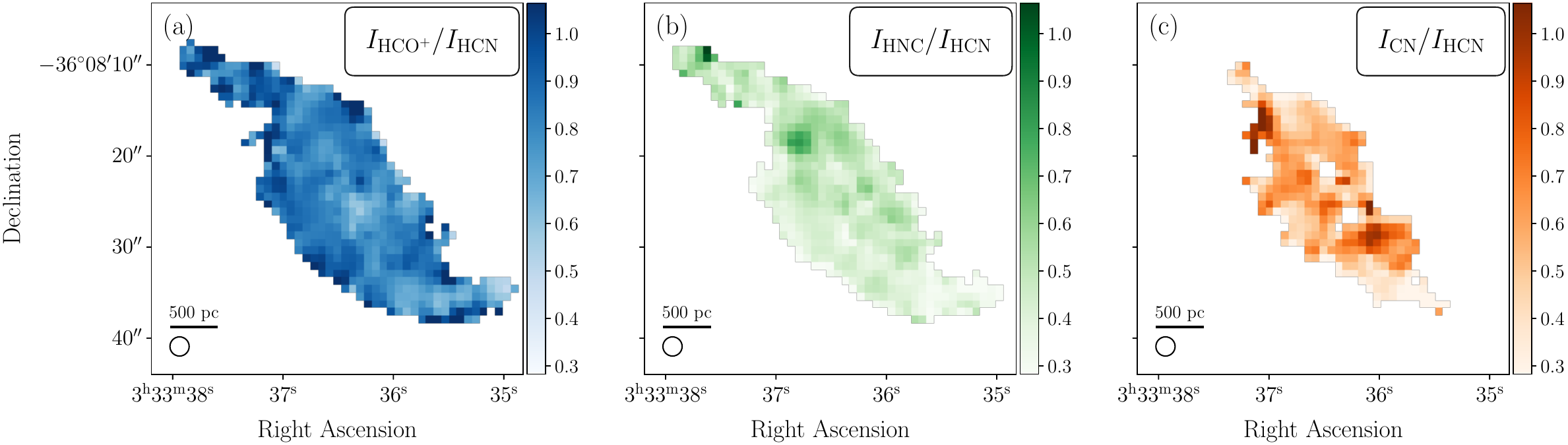}
    \end{subfigure}%
    \begin{subfigure}{0.98\linewidth}
        \includegraphics[width=\linewidth]{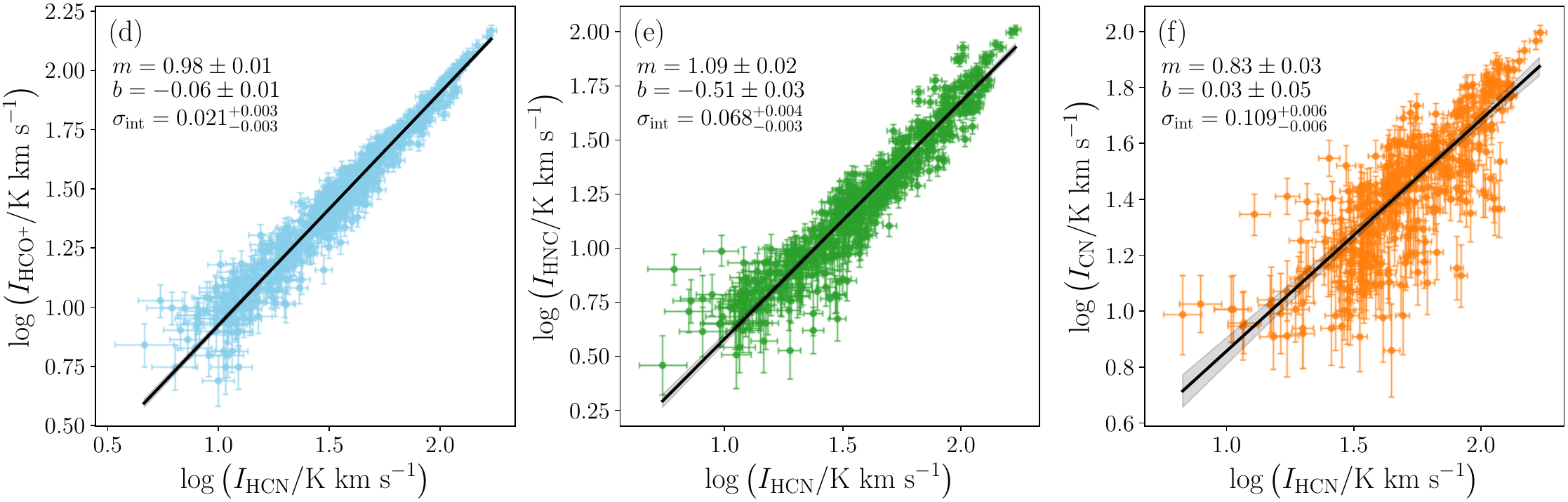}
    \end{subfigure}%
    \caption{The intensity ratios between three additional dense gas tracers and HCN, in units of K km s$^{-1}$. Along the top row, we show the (a) \ihco/\ihcn, (b) \ihnc/\ihcn, and (c) \icn/\ihcn \ intensity ratios. Only spaxels that are detected in both emission lines are included. The colour bar has been matched between the three panels to include the $2.5^{\rm{th}}-97.5^{\rm{th}}$-percentile range of the three ratios combined. In the bottom left corner, we show the matched beam size of $2.108$ arcsec and a scale bar of $500$ pc. Along the bottom row, we show scatter plots for the three ratios (d) \ihco \ versus \ihcn, (e) \ihnc \ versus \ihcn, and (f) \icn \ versus \ihcn, with linear fits from \textsc{Linmix} and the $95^{\rm{th}}$-percentile range of the fits. The error bars indicate the uncertainties on each emission line, and we provide the values for the slope, intercept, and intrinsic scatter of each relation.}
    \label{fig:HCN_ratios}
\end{figure*}

We characterize the physical and chemical conditions of the ISM in NGC 1365 using three additional dense gas tracers, HCO$^{+}$, HNC, and CN. These three tracers have been previously observed in different capacities in star-forming galaxies and in U/LIRGs on both global and resolved scales (see e.g. \citealt{Aalto2002, Aalto2012, Kohno2005, Papadopoulos2007, Imanishi2007, Imanishi2009, Imanishi2016a, Imanishi2016b, Imanishi2017, Baan2008, Privon2015, Privon2017, Li2021, Saito2022a, Wilson2023, Ledger2024}). Historically, the intensity ratios between these three tracers and HCN have provided different diagnostics of the ISM conditions, as they each may offer insights into the temperatures and densities of the ISM and available chemical evolutionary pathways and molecular abundances. We use the $200$ pc resolution moment 0 maps of \ihcn, \ihco, \ihnc, and \icn \ to produce intensity ratio maps for \ihco/\ihcn, \ihnc/\ihcn, and \icn/\ihcn. Along the top row of Figure \ref{fig:HCN_ratios}, we present the maps with colour bars that have been matched at a minimum and maximum value of $0.283$ and $1.064$, respectively. These two values give the $2.5^{\rm{th}}-97.5^{\rm{th}}$-percentile range of the \textit{combined} data for the three ratios. The scatter plots of these three ratios maps are shown along the bottom row of Figure \ref{fig:HCN_ratios}, with \textsc{Linmix} fits as the black solid line with the shaded region giving the $95^{\rm{th}}$-percentile range. We further discuss the physical implications of these three dense gas intensity ratios and compare with other literature in Section \ref{subsec:discuss_hcn_ratios}.

The \ihco/\ihcn \ ratio is shown in Figure \ref{fig:HCN_ratios}a. The ratio scatters between $0.46-1.94$ in the $200$ pc data, with a median value of $0.83$ which indicates that, on average, \ihcn \ is brighter than \ihco \ in NGC 1365. The ratio map is mostly smooth with very few regions of enhanced or diminished \ihco/\ihcn. Indeed, the lack of scatter is further demonstrated in Figure \ref{fig:HCN_ratios}d, where we plot \ihco \ versus \ihcn. We find that the two are highly correlated with a linear slope of $0.98\pm0.01$.

The \ihnc/\ihcn \ ratio is shown in Figure \ref{fig:HCN_ratios}b. The median ratio is $0.44$ in the $200$ pc data, with a scatter between $0.16-1.30$, and we thus find that \ihcn \ is consistently brighter by a factor of $\sim2.3$ than \ihnc \ in NGC 1365. As with \ihco/\ihcn, the \ihnc/\ihcn \ ratio map is mostly smooth across NGC 1365. However, there is one pocket (corresponding to region N2 from our previous analysis) with a higher \ihnc/\ihcn \ median ratio of $0.66$. Clearly, there are different physical conditions in this region that are driving higher \ihnc \ emission (as can be seen in Figure \ref{fig:moment0}), which we discuss further in Section \ref{subsec:discuss_hcn_ratios}. \ihnc \ and \ihcn \ are correlated with a slightly superlinear slope of $1.09\pm0.02$.

Finally, the \icn/\ihcn \ ratio is shown in Figure \ref{fig:HCN_ratios}c. There are fewer spaxels that are detected in both CN and HCN, due to the poorer sensitivity of the CN emission. The ratio scatters between $0.16-1.72$ and has a median value of $0.55$ in the $200$ pc data. Interestingly, there is more variation in the \icn/\ihcn \ ratio in NGC 1365 compared to \ihco/\ihcn \ or \ihnc/\ihcn, as shown by the intrinsic scatter in Figure \ref{fig:HCN_ratios}f. The slope of the fit between these lines is sublinear and $0.82\pm0.03$. None of the variations visually appear to have any significant connection to the nine visually identified regions from our previous analysis.

\section{Discussion}
\label{sec:discussion}

\subsection{\texorpdfstring{Lower resolution maps miss key variations in \fdense, \sfemol, and \sfedense }{Lower resolution maps miss key variations in fdense, sfemol, and sfedense}}
\label{subsec:discuss_full_galaxy}

Observations of dense gas and star formation have progressed from primarily global analyses measuring the total dense molecular gas mass in bright, star-forming galaxies, to resolving individual star-forming clumps and dense clouds of molecular gas. In a recent summary, \citet{Neumann2025} combine years of dense gas observations to show the dense gas-star formation relation across orders of magnitude in HCN luminosity and SFR. The authors combine observations on multiple scales, from clouds and clumps to parts of and entire galaxies. While an overall relationship exists between $L_{\rm{HCN}}$ and SFR, as initially presented by \citet{Gao2004}, there is clear scatter within the higher resolution observations that may be missed on global scales.

High resolution observations are necessary to understand the nuanced connection between dense gas and star formation. When we compare our highest resolution $200$ pc observations with smoothed $800$ pc maps, Figures \ref{fig:summary_fdense}, \ref{fig:summary_sfemol}, and \ref{fig:summary_sfedense} show that the extent of key variations in \fdense, \sfemol, and \sfedense \ is no longer observed. The peak dense gas fraction in NGC 1365, when smoothed to $800$ pc, is \fdense$\ = 0.34$. However, the $200$ pc resolution observations have a peak at \fdense $\ = 0.60$, nearly a factor of $1.8$ higher. Without the higher resolution data, the pockets of molecular gas clouds that are up to $\sim60\%$ dense gas would be missed. The same argument can be made for both \sfemol \ and \sfedense, where the peak values for the $200$ pc versus $800$ pc resolution data differ by a factor of $2$ and $2.5$, respectively.

High resolution observations of dense gas tracers are challenging to obtain, both because the tracer molecules have weaker emission and because specific physical and chemical ISM conditions are necessary to produce the molecules themselves. However, when performing dense gas studies, the cloud-scale resolution is necessary to resolve the variations that are consistent with our work and others (e.g. \citealt{Bigiel2015, Usero2015, Gallagher2018, Bemis2019}). Otherwise, an interpretation that \fdense \ or \sfedense \ are \textit{always} constant may be misleading. Even at kpc scales, the resolution may not be sufficient to fully resolve the variations that are observed in the ISM. It is likely that even \textit{higher} resolution observations than our own are required to fully understand the dense gas-star formation picture, since in our intensity maps we still find structure that is of order the size of the beam (Figure \ref{fig:moment0}).

\subsection{\texorpdfstring{Importance and drivers of the variations in \fdense \ and \sfedense \ in NGC 1365}{Importance and drivers of the variations in fdense and sfedense in NGC 1365}}
\label{subsec:discuss_fdense_sfedense}

The main goal of our analysis is to decipher whether \fdense \ or \sfedense \ is responsible for driving the local regions of enhanced \sigmasfr \ along the circumnuclear in NGC 1365. Our results show that \textit{both} may contribute in combined or different ways, and that there does not appear to be a preferred driver of star formation (see similar results in e.g. \citealt{Ellison2020a, Ellison2020b} and for merging galaxies in \citealt{Thorp2022, Garay2023, Garay2025}). Indeed, we find that \fdense \ is higher in all nine individual regions compared to the ``Other spaxels'', indicating that a potential reservoir of dense molecular gas is pervasive along the circumnuclear ring. There are fewer peaks in \sfedense \ along the ring, but still pockets where \sfedense \ is clearly enhanced and driving star formation (region N2, for example, where \sfedense \ peaks but \fdense \ is lower than other nearby regions).

\begin{figure}
    \centering
    \includegraphics[width=0.98\columnwidth]{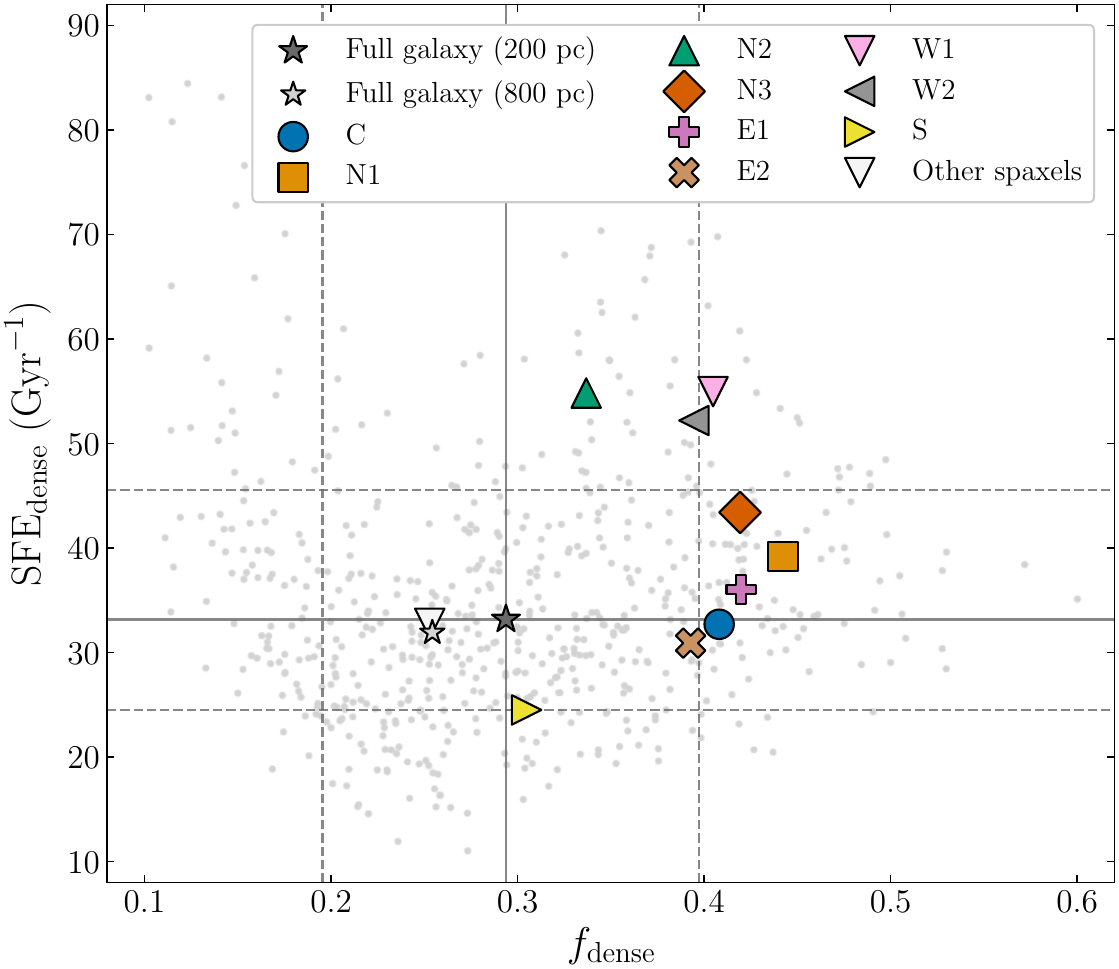}
    \caption{Both \fdense \ and \sfedense \ may contribute to enhanced star formation in NGC 1365. We plot the scatter of \fdense \ versus \sfedense \ (Gyr$^{-1}$) for the full $200$ pc map as the small, gray background points. The different symbols provide the median \fdense$-$\sfedense \ combination for each of the individual regions considered in this work, including the full galaxy at $200$ and $800$ pc and the ``Other spaxels''. The vertical and horizontal lines are for the full galaxy ($200$ pc) and show the median value (solid) and $16^{th}-84^{th}$-percentile ranges (dashed) of \fdense \ and \sfedense.}
    \label{fig:sfedense_fdense}
\end{figure}

Interestingly, the peaks in \sfedense \ do not necessarily coincide with the peaks in \fdense. We quantify the relative importance of \fdense \ and \sfedense \ and show that both are responsible for driving star formation using Figure \ref{fig:sfedense_fdense}. We show the \fdense$-$\sfedense \ plane, including the full scatter of the $200$ pc data as the gray background points. The vertical and horizontal solid lines show the median values of \fdense \ and \sfedense \ for the $200$ pc data, respectively. We also show the $16^{th}$ and $84^{th}$ percentile values for the $200$ pc data as dashed vertical and horizontal lines. The median values of \fdense$-$\sfedense \ for each of the nine individual regions, as well as the full galaxy at $200$ and $800$ pc and the ``Other spaxels'', are shown as different coloured symbols. In this \fdense$-$\sfedense \ plane, all of the regions that are to the right of the $84^{th}$-percentile line of \fdense, but within the $16^{th}-84^{th}$-percentile range of \sfedense, are likely to have enhanced \sigmasfr \ that is primarily driven by \fdense. Conversely, regions that are above the $84^{th}$-percentile line of \sfedense, but within the $16^{th}-84^{th}$-percentile range of \fdense, are likely to have enhanced \sigmasfr \ that is primarily driven by \sfedense.

What regions have star formation primarily driven by \fdense \ or \sfedense? Using Figure \ref{fig:sfedense_fdense}, we find that four regions, N1, N3, E1, and C, are driven primarily by \fdense, while one region, N2, is driven primarily by \sfedense. Regions W1 and W2 are driven by a combination of \fdense \ and \sfedense. Interestingly, three of the regions that have median \fdense \ values close to or above the $84^{th}$-percentile line, are associated with the location of the AGN (region C) or the location of the outflow driven by the AGN (region E1 and E2). We caution that the conversion of both SFR and HCN luminosity into physical quantities may be impacted by the AGN and, therefore, the exact interpretation of the driver of enhanced \sigmasfr \ in these regions would require further multi-wavelength analysis. In general, we may conclude that both \fdense \ and/or \sfedense \ may be responsible for driving the $200$ pc scale variations in \sigmasfr \ in NGC 1365. What may be some of the physical drivers of the variations in these quantities?

The three peaks in \sigmasfr \ in the northern arm coincide with an end of the stellar bar that has been kinematically shown to be feeding molecular gas onto the circumnuclear ring \citep{Schinnerer2023, Liu2023}. Indeed, as the gas funnels onto the ring, it may experience high intensity shocks that increase the density of the ISM \citep{Athanassoula1992, Sormani2015}. We find that \fdense \ is increased in regions N1 and N3, consistent with the direction of flow of gas onto the ring from the bar. There are additional regions of enhanced \fdense \ along the circumnuclear ring, particularly on the eastern arm, that are in the direction of the biconical outflow (toward the observer) from the AGN \citep{Gao2021}. It may also be the case that molecular gas is being swept up and shocked by the outflow in this direction, leading to higher \fdense. HCN emission is commonly found in outflows (see e.g. \citealt{Aalto2012, Querejeta2016, Querejeta2019}), and gas excitation due to the outflow or other shock mechanisms may also explain the increased \fdense, instead of an increased density scenario.

We find a peak in \fdense \ in the centre of NGC 1365 near the AGN. However, the peak \fdense \ does not correspond with a peak in \sigmasfr. One explanation for this result is that we are finding molecular gas that has been compressed to higher densities by the presence of the supermassive black hole and feeding onto the AGN. Some observations find a decrease in the central molecular gas in AGN host galaxies \citep{Ellison2021b, Alonso2023, Garcia2024}; however, our results remain consistent as, overall, \sigmamol \ peaks along the circumnuclear ring and is lower in the vicinity of the AGN (Figure \ref{fig:surface_densities}). Our data would be consistent with a scenario where any molecular gas that has been funneled to the central region may be compressed and providing fuel for the AGN \citep{Sternberg1994, Davies2012, Davies2014}.

An additional explanation is that the peak \fdense \ is an \textit{overestimation} due to the impact of the AGN on the emissivity of HCN. Indeed, IR-pumping due to the AGN is a mechanism that may be at play and result in increased HCN emission (\citealt{Matsushita2015}, but see also \citealt{Stuber2023, Stuber2025a, Stuber2025b, Thorp2026} for examples in M51). In addition, in our Galaxy, HCN emission has been observed to be dominated by non-star forming gas \citep{Priestley2024, Priestley2026, Grozdanova2026} and may be boosted via electrons and other non-density related mechanisms (e.g. \citealt{Goldsmith2017, Santa2023}). While we do not explicitly see an increase in \ihcn \ in the centre (Figure \ref{fig:moment0}a), a more comprehensive, multi-wavelength analysis would be necessary to fully count out the impact of the AGN on HCN emissivity. Some observational work finds that the hard X-ray emission from the AGN will actually dissociate the molecular gas and leave a ``void'' within the sphere of influence of the black hole \citep{Garcia2021, Garcia2024}. However, those observations are below our resolution threshold, on the order of $\sim50$ pc, and our data are likely insufficient to confirm this physical mechanism in the closest vicinity of the AGN.

\sfedense \ also varies significantly along the circumnuclear ring, with peaks in the north region N2 and the western regions W1 and W2 of $\gtrsim50$ Gyr$^{-1}$. Therefore, in these regions, if gravitational collapse were to proceed unimpeded, the dense molecular gas would be consumed within $\sim20$ Myr. In Section \ref{subsubsec:discuss_hnc_hcn}, we use the \ihnc/\ihcn \ intensity ratio to estimate gas temperature in NGC 1365. We find that the molecular gas is coldest in N2, with a temperature of $\sim15$ K, consistent with colder gas being more likely to collapse into stars.

Our conversion of \icont \ to \sigmasfr \ ignores any potential contamination from dust and/or the AGN which would lead to an \textit{overestimation} of the actual SFR. In that case, \sfedense=\sigmasfr/\sigmadense \ would also be \textit{overestimated}, leading to a vertical shift downward in the \fdense$-$\sfedense \ plane of Figure \ref{fig:sfedense_fdense} in the regions most impacted by the AGN (likely regions C, E1, and E2). We already identify these regions as having star formation primarily driven by \fdense, so any contamination would act to strengthen our result.

Our results are therefore consistent with a picture where the peaks in \sigmasfr \ can be locally dominated by \textit{either} increased \fdense \ \textit{or} increased \sfedense, or both. On $200$ pc scales, we find that there is a balance between \fdense \ and \sfedense \ where both may contribute equally (or differently) to star formation. Our results are therefore in agreement with previous works that \fdense \ and \sfedense \ will both vary on resolved scales in galaxies, dependent on the local conditions of the ISM, position in the disc or along the circumnuclear ring, and connection with the larger scale motions and physics of the galaxy \citep{Bigiel2015, Usero2015, Gallagher2018, Bemis2019}.

\begin{figure*}
    \centering
    \includegraphics[width=0.98\linewidth]{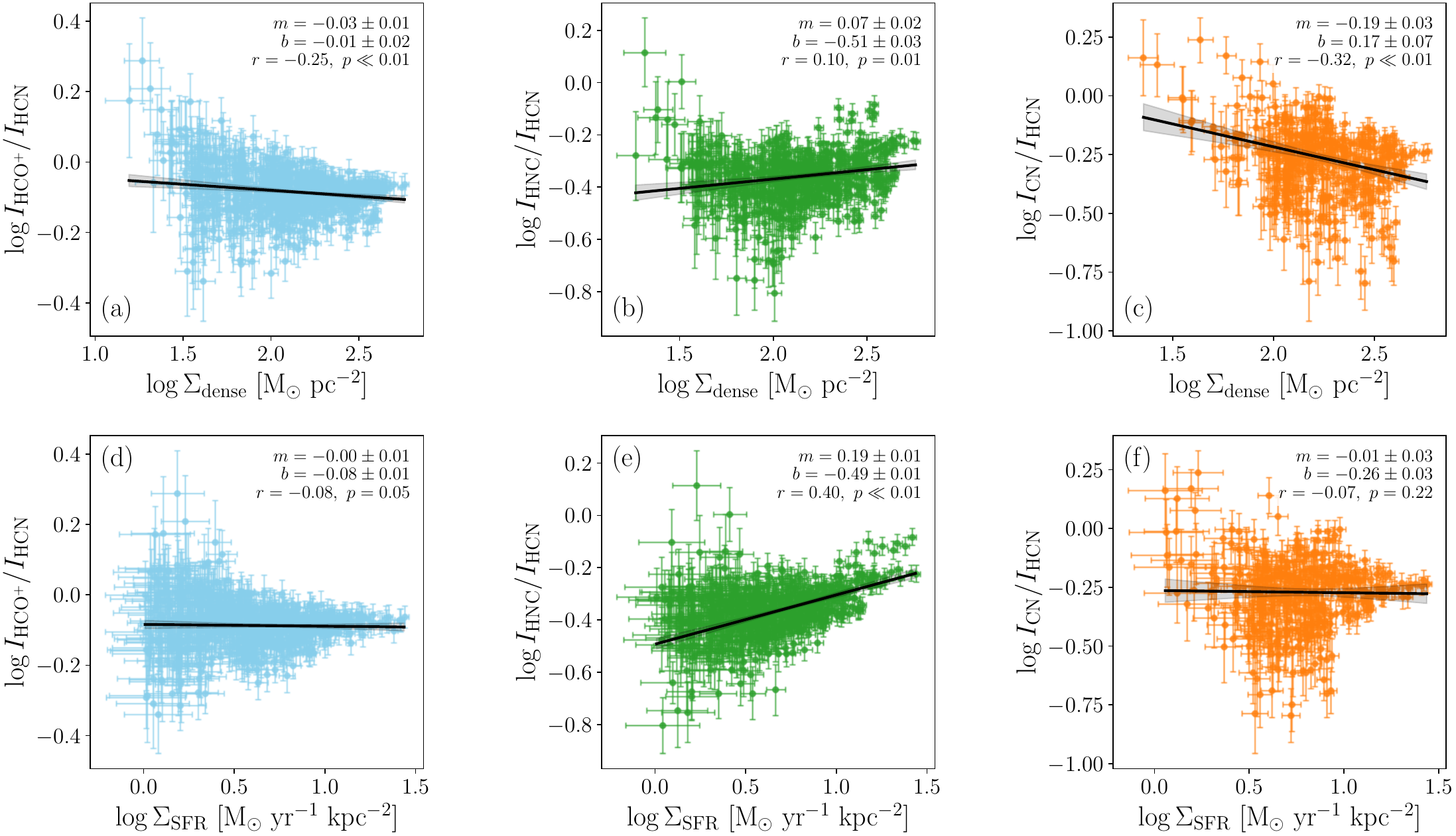}
    \caption{The \ihco/\ihcn, \ihnc/\ihcn, and \icn/\ihcn \ intensity ratios plotted as functions of \sigmadense \ (top row) and \sigmasfr \ (bottom row). The black linear fits are from \textsc{Linmix} and the $95^{\rm{th}}$-percentile range of the fits is shown as the shaded regions. The slope and intercept is provided on each panel. Error bars indicate uncertainties on the individual quantities.}
    \label{fig:dense_physical}
\end{figure*}

\subsection{Physical interpretations of the additional line ratios}
\label{subsec:discuss_hcn_ratios}

Our analysis benefits from the contributions of additional dense gas tracers, adding valuable insights to the existing high-resolution picture in galaxies. While observations do exist of HCO$^{+}$, HNC, and CN in U/LIRGs, it is rare to have a completely spectral survey where their emission can be compared at matched resolution scales with HCN at $200$ pc resolution. In this subsection, we discuss the physical importance of each of the three line ratios and compare with previous literature. To support our discussion, Figure \ref{fig:dense_physical} shows the \ihco/\ihcn, \ihnc/\ihcn, and \icn/\ihcn \ intensity ratios as functions of both \sigmadense \ and \sigmasfr. We include \textsc{Linmix} fits with their $95^{\rm{th}}$-percentile ranges plotted as shaded regions. The slope and intercept values are provided in each panel of Figure \ref{fig:dense_physical}, alongside the Pearson $r$ correlation coefficient and its significance ($p$-value).

\subsubsection{\texorpdfstring{\ihco/\ihcn \ in NGC 1365}{hco/hcn in NGC 1365}}
\label{subsubsec:discuss_hco_hcn}

HCN and HCO$^{+}$ are two of the earliest dense gas tracers to be detected in extragalactic systems \citep{Nguyen1992}. The \ihco/\ihcn \ intensity ratio has been used as a way to distinguish between starburst and AGN regions (see e.g. \citealt{Kohno2005, Krips2008, Imanishi2009} and references therein), due to the potential HCN abundance enhancement near X-ray emitting sources \citep{Meijerink2006} and IR pumping of HCN (1-0) near AGN \citep{Aalto1995, Garcia2006, Weiss2007}. The expectation was that the \ihco/\ihcn \ intensity ratio is lower in a galaxy with an AGN than a starburst, and \ihco/\ihcn \ decreases with increasing IR luminosity \citep{Papadopoulos2007, Krips2008}. Indeed, \citet{Kohno2005} suggest that HCN-enhanced Seyferts with \ihco/\ihnc \ $\lesssim0.56$ would host ``pure'' AGNs, while larger ratio values closer to $\sim1$ are indicative of starbursts.

More recent observations on kpc and sub-kpc scales find that \ihco/\ihcn \ fails (or at least has varying degrees of success) as an AGN diagnostic \citep{Privon2020, Li2021, Butterworth2022, Eibensteiner2022, Thorp2026}. Using the Surveying the Whirpool galaxy at Arcseconds with NOEMA\footnote{The Northern Extended Millimeter Array (NOEMA).} (SWAN) survey, both \citet{Stuber2025b} and \citet{Thorp2026} find that \ihco/\ihcn \ varies across the disc of M51. The ratio is smallest in the central region near the position of the AGN, but the decreased ratio extends well beyond the impact area of the AGN \citep{Thorp2026}. Some works suggest that $100$ pc resolution or better is required for the \ihco/\ihcn \ ratio to accurately trace X-ray dominated regions and distinguish them from photoionization regions \citep{Privon2020, Li2021, Eibensteiner2022, Butterworth2025, Thorp2026}.

There is slight evidence from Figure \ref{fig:dense_ratios}a that \ihco/\ihcn \ decreases in the central region C near the AGN, but likely any variations are below the resolution of our observations. In particular, region C has a lower median \ihco/\ihcn \ of $0.70$, compared to the global median value of $0.83$; although, region S also has a lower median \ihco/\ihcn \ of $0.77$. In general, our results are consistent with the other higher resolution observations and we do not find strong variations in the \ihco/\ihcn \ intensity ratio in NGC 1365 related to the star-forming circumnuclear ring or central AGN region. This result favours the scenario where changes in \fdense \ are due to variations in gas density and not HCN emissivity, as any impact on only HCN emissivity due to the AGN (such as IR-pumping) would likely also be seen in the \ihco/\ihcn \ intensity ratio. We find no correlation ($r=-0.08$, $p=0.05$) between \ihco/\ihcn \ and \sigmasfr \ (Figure \ref{fig:dense_physical}d), and a negative correlation ($r=-0.25$, $p\ll0.01$) between \ihco/\ihcn \ and \sigmadense \ that is driven primarily by high \ihco/\ihcn \ at the lowest \sigmadense. A complete multi-wavelength analysis, including optical AGN diagnostics, like the Baldwin-Phillips-Terlevich (BPT) diagram \citep{Baldwin1981}, and X-ray observations in NGC 1365 would be necessary to fully disentangle the impact of the AGN and outflow on the \ihco/\ihcn \ intensity ratio.

\subsubsection{\texorpdfstring{\ihnc/\ihcn \ in NGC 1365}{hnc/hcn in NGC 1365}}
\label{subsubsec:discuss_hnc_hcn}

HNC is more challenging to observe in external galaxies because it is typically weaker than most other dense gas tracers \citep{Huettemeister1995}. Indeed, our results show that it is roughly $\sim2.3$ times weaker on average than the HCN emission. However, variations do exist in the strength of HNC emisson in dark clouds, normal galaxies, and LIRGs \citep{Harju1989, Aalto2002, Perez2007}, and sometimes \ihnc/\ihcn $\ >1$.

On resolved scales, the \ihnc/\ihcn \ ratio has been used as a temperature probe in the MW \citep{Hacar2020} and as a tracer of UV field strength in M83 \citep{Harada2024}. The temperature dependence of the \ihnc/\ihcn \ ratio is a result of temperature-dependent gas-grain chemistry changing the abundances of the two molecules (see e.g. \citealt{Graninger2014}). In their observations, \citet{Hacar2020} find a correlation between \ihnc/\ihcn \ and temperature, described as

\begin{align}
    T_{\text{K}} \ [\text{K}] &= 10 \times \left[ \frac{I(\text{HCN})}{I(\text{HNC})} \right], \frac{I(\text{HCN})}{I(\text{HNC})}\leq 4, \\
    T_{\text{K}} \ [\text{K}] &= 3 \times \left[ \frac{I(\text{HCN})}{I(\text{HNC})} - 4 \right] + 40, \frac{I(\text{HCN})}{I(\text{HNC})}> 4.
\end{align}

\noindent We can apply this relationship to our data and estimate the temperature distribution of the dense molecular gas in NGC 1365, with the caveat that this relation is calibrated using observations in the MW and may not hold in extragalactic systems(see e.g. \citealt{Eibensteiner2022, Martinez2023, Stuber2025b}). We find that the ISM temperature has a median of $23$ K in NGC 1365, and varies between $18.9-28.4$ K within the $16^{\rm{th}}-84^{\rm{th}}$-percentile range. The lowest temperatures are of order $\sim15$ K and correspond to region N2, which has the minimum \ihnc/\ihcn \ intensity ratio in NGC 1365. Overall, the temperature distribution of the ISM in NGC 1365 does not vary significantly and the dense molecular gas is cold, of order $\sim20$ K.

\ihnc/\ihcn \ has also been show to correlate with UV luminosity in planetary nebulae \citep{Bublitz2019} and galaxies \citep{Harada2024}. \citet{Harada2024} tested the results of \citet{Hacar2020} in M83 using $40-50$ pc resolution ALMA observations of \ihnc/\ihcn. They conclude that the ratio becomes higher with higher SFR in the central region of M83, but does not vary with SFR, SFE, or column density in the bar-ends. \citet{Harada2024} find that \ihnc/\ihcn \ correlates with both \sigmadense \ and \sigmasfr \ in the central region, which implies an increasing \ihnc/\ihcn \ with increasing temperature (assuming higher SFR leads to higher kinetic temperatures of the gas), opposite to \citet{Hacar2020}. While we do not have UV observations, we can test whether \ihnc/\ihcn \ correlates with \sigmadense \ and \sigmasfr. Figure \ref{fig:dense_physical} shows that \ihnc/\ihcn \ is positively correlated with both \sigmadense \ ($r=0.10$, $p\ll0.01$) and \sigmasfr \ ($r=0.40$, $p\ll0.01$). Our results are therefore consistent with those of \citet{Harada2024} that \ihnc/\ihcn \ may be a good tracer of UV-field strength on resolved scales in the centres of star-forming galaxies.

\subsubsection{\texorpdfstring{\icn/\ihcn \ in NGC 1365}{cn/hcn in NGC 1365}}
\label{subsubsec:discuss_cn_hcn}

The relationship between CN and HCN has been observed on resolved scales in a number of different galaxies, particularly in U/LIRGs where CN is bright (see e.g. \citealt{Aalto2002, Ledger2021, Wilson2023}). Most recently, \citet{Wilson2023} observed the \icn/\ihcn \ intensity ratio on $30-400$ pc scales in nine nearby star-forming galaxies and U/LIRGs\footnote{Similar to our analysis, \citet{Wilson2023} measure the brightest CN hyperfine grouping and do not include the fainter grouping in their analysis.}. The authors find a constant \icn/\ihcn \ ratio of $0.86\pm0.07$, and that the ratio shows a mild trend (increase of $\sim1.3$ per dex) with \sigmasfr. At our $200$ pc resolution, we find that there are large variations (intrinsic scatter of $0.109^{+0.006}_{-0.006}$ dex) in \icn/\ihcn \ that do not appear visually connected with regions of enhanced \sigmasfr. We find that \icn/\ihcn \ has no correlation with \sigmasfr, with $r=-0.07$, $p=0.22$. We do find that \icn/\ihcn \ is anti-correlated with \sigmadense \ ($r=-0.32$, $p\ll0.01$), suggesting that gas density is responsible for variations in the ratio in NGC 1365 (Figure \ref{fig:dense_physical}c). We caution that the CN observations used in this work have worse sensitivity than the HCN observations. Overall, the distribution of \icn \ and \ihcn \ in Figure \ref{fig:moment0} is consistent with the picture that CN also traces dense molecular gas along the circumnuclear ring of NGC 1365.

\section{Conclusions}
\label{sec:conclusion}

We present new ALMA observations of HCN $(1-0)$, HCO$^{+}$ $(1-0)$, HNC $(1-0)$, and the $93$ GHz radio continuum in NGC 1365 at matched $200$ pc resolution. When combined with archival CO $(1-0)$ and CN $(1-0)$ observations, we obtain a complete picture of the dense molecular gas, star formation, and physical and chemical conditions of the ISM in this galaxy. Our results are primarily observational and allow us to examine whether \fdense \ or \sfedense \ is the primary driver of enhanced \sigmasfr \ along the circumnuclear ring of NGC 1365. Our main conclusions are as follows:

\begin{itemize}
    \item $200$ pc resolution data or better is necessary to identify the peak variations in \fdense, \sfemol, and \sfedense. When we smooth to $800$ pc resolution, which is still sub-kpc scales, we lose key information and underestimate the peak \fdense, \sfemol, and \sfedense \ values by factors of $1.8$, $2$, and $2.5$, respectively. We still find that there is likely structure that is sub-beam, and higher resolution observations are necessary to understand the full extent of the variations in NGC 1365.
    \item We visually identify nine regions based on the \sigmasfr \ maps and measure \fdense \ and \sfedense \ in each region. We find that \fdense \ is higher in each region compared to the ``Other spaxels'' not included in any region. \sfedense \ is enhanced in pockets along the circumnuclear ring, and shows less intrinsic scatter than \sfemol \ within individual regions. Using Figure \ref{fig:sfedense_fdense}, we find that four regions have star formation that is most likely driven by \fdense, whereas we find only one region that has primarily \sfedense \ driven star formation. Two regions have a combination of both \fdense \ and \sfedense \ driving star formation. Therefore, we conclude that variations in both \fdense \ and/or \sfedense \ are responsible for the enhanced SFR along the circumnuclear ring in NGC 1365. 
    \item Additional dense gas tracers provide valuable insights into the physical and chemical conditions of the ISM in NGC 1365.
    \begin{itemize}
        \item The \ihco/\ihcn \ intensity ratio is smooth and we are unable to distinguish the circumnuclear ring and AGN region from the rest of the disc at $200$ pc resolution. \ihco/\ihcn \ anti-correlates with \sigmadense \ and has no correlation with \sigmasfr.
        \item The \ihnc/\ihcn \ intensity, when used as a temperature probe \citep{Hacar2020}, suggests that the dense molecular ISM is $\sim20$ K in the central region, with little to no variation and only one pocket of colder, $\sim15$ K gas, that overlaps with a peak in \sfedense. Otherwise, \ihnc\ihcn \ correlates with both \sigmadense \ and \sigmasfr, confirming that it traces UV-field strength in galaxies \citep{Harada2024}.
        \item The \icn/\ihcn \ intensity ratio varies across the centre of NGC 1365, although we caution that the sensitivity of the CN observations is lower and we have fewer spaxels detected than HCN. \icn/\ihcn \ does not correlate with \sigmasfr \ and anti-correlates with \sigmadense. 
    \end{itemize}
\end{itemize}

Our work confirms previous results that suggest the \fdense \ and \sfedense \ are not constant on resolved scales in galaxies and may both contribute in significant ways to drive star formation in highly star-forming systems. Future observations in large samples of galaxies are necessary to understand the extent and persistence of the variations in different galaxy environments. Combining standard tracers (e.g. CO, HCN, and radio continuum) with additional lines (e.g. HCO$^{+}$, HNC, CN) in spectral surveys will continue to add important nuance to obtain the full picture of the physical and chemical conditions of the ISM in dense, star-forming, molecular gas.

\section*{Acknowledgements}

We respectfully acknowledge the L\textschwa\textvbaraccent {k}$^{\rm w}$\textschwa\ng{}\textschwa n Peoples on whose traditional territory the University of Victoria stands and the Songhees, Esquimalt and $\underline{\text{W}}\acute{\text{S}}$ANE$\acute{\text{C}}$ peoples whose relationships with the land continue to this day. As we explore the shared sky, we acknowledge our responsibilities to honour those who were here before us, and their continuing relationships to these lands. We strive for respectful relationships and partnerships with all the peoples of these lands as we move forward together towards reconciliation and decolonization.

This paper makes use of the following ALMA data:

\noindent ADS/JAO.ALMA\#2024.1.00317.S
ADS/JAO.ALMA\#2015.1.01135.S

ALMA is a partnership of ESO (representing its member states), NSF (USA) and NINS (Japan), together with NRC (Canada), MOST and ASIAA (Taiwan), and KASI (Republic of Korea), in cooperation with the Republic of Chile. The Joint ALMA Observatory is operated by ESO, AUI/NRAO and NAOJ. The National Radio Astronomy Observatory is a facility of the National Science Foundation operated under cooperative agreement by Associated Universities, Inc.

The research of SLE and CDW is supported by grants from the Natural Sciences and Engineering Research Council of Canada (NSERC). The research of CDW is also supported by grants from the Canada Research Chairs program (CRC-2022-00184). T.S. was supported by Daiichi-Sankyo ``Habataku'' Support Program for the Next Generation of Researchers and JSPS KAKENHI Grant Numbre JP26K07150.

The authors acknowledge the use of the Canadian Advanced Network for Astronomy Research (CANFAR) Science Platform. Our work used the facilities of the Canadian Astronomy Data Center, operated by the National Research Council of Canada with the support of the Canadian Space Agency, and CANFAR, a consortium that serves the data-intensive storage, access, and processing needs of university groups and centres engaged in astronomy research.

This research has made use of the following software packages: \textsc{ASTROPY}\footnote{https://www.astropy.org/}, a community-developed core \textsc{PYTHON} package for astronomy \citep{astropy2013, astropy2018, astropy2022}, \textsc{CASA}\footnote{https://casa.nrao.edu/} \citep{McMullin2007, CASA2022}, \textsc{MATPLOTLIB}\footnote{https://matplotlib.org/} \citep{Hunter2007}, \textsc{NUMPY}\footnote{https://numpy.org/} \citep{harris2020}, \textsc{SciPy}\footnote{https://scipy.org/} \citep{scipy2020}, and \textsc{SPECTRAL-CUBE}\footnote{https://spectral-cube.readthedocs.io/en/latest/} \citep{Ginsburg2019}.

\bibliographystyle{mnras}

\bibliography{dense_ngc1365}

\begin{appendix}

\section{\texorpdfstring{Table summary of the \fdense, \sfemol, and \sfedense \ values}{Table summary of the fdense, sfemol, and sfedense values}}
\label{ap:region_summary}

We provide a tabulation of the different \fdense, \sfemol, and \sfedense \ values in each region that is visually selected based on peaks in \sigmasfr \ in NGC 1365, as defined in Section \ref{subsubsec:region_definition}. Table \ref{tab:summary_table} gives the number of pixels included within each of the nine regions, as well as the $16^{\rm{th}}$, $50^{\rm{th}}$, and $84^{\rm{th}}$ percentiles for \fdense, \sfemol, and \sfedense. We note that the calculation of any mean with an uncertainty would require the integration of calibration, measurement, and systematic uncertainties, such as variations in the \alphaco \ and \alphahcn \ conversion factors, as well as robustly accounting for correlations between individual pixels within the beam area. A conservative estimate of an uncertainty would be $\sim0.15$ dex. Table \ref{tab:summary_table} also includes the number of pixels and percentiles for each of the full galaxy measurements, at both $200$ and $800$ pc, as well as for the ``Other spaxels'' not included in any of the nine regions.

\begin{table*}
    \centering
    \caption{The $16^{\rm{th}}$, $50^{\rm{th}}$, and $84^{\rm{th}}$ percentile values for \fdense, \sfemol, and \sfedense \ in each of the individual regions in NGC 1365. The distributions of these quantities can be seen in Figures \ref{fig:summary_fdense}, \ref{fig:summary_sfemol}, and \ref{fig:summary_sfedense}. $N_{\rm{pix}}$ is the number of pixels within each region.}
    \renewcommand{\arraystretch}{1.5}
    \setlength{\tabcolsep}{12pt}
    \begin{tabular}{c|c|ccc|ccc|ccc}
        \hline
        Region & $N_{\rm{pix}}$ & \multicolumn{3}{c|}{\fdense} & \multicolumn{3}{c|}{\sfemol \ (Gyr$^{-1}$)} & \multicolumn{3}{c}{\sfedense \ (Gyr$^{-1}$)} \\
        & & $16^{\rm{th}}$ & $50^{\rm{th}}$ & $84^{\rm{th}}$ & $16^{\rm{th}}$ & $50^{\rm{th}}$ & $84^{\rm{th}}$ & $16^{\rm{th}}$ & $50^{\rm{th}}$ & $84^{\rm{th}}$ \\
        \hline
        Full (200 pc) & 607 & 0.20 & 0.29 & 0.40 & 5.67 & 9.17 & 15.64 & 24.51 & 33.18 & 45.54 \\
        Full (800 pc) & 71 & 0.17 & 0.25 & 0.31 & 4.42 & 7.49 & 11.53 & 23.88 & 31.91 & 38.67 \\
        \hline
        C & 27 & 0.36 & 0.41 & 0.52 & 10.30 & 14.09 & 19.45 & 28.44 & 32.70 & 38.88 \\
        N1 & 18 & 0.40 & 0.44 & 0.50 & 14.17 & 16.68 & 18.89 & 32.90 & 39.20 & 41.68 \\
        N2 & 18 & 0.30 & 0.34 & 0.36 & 12.59 & 19.00 & 24.51 & 43.92 & 54.83 & 68.19 \\
        N3 & 18 & 0.38 & 0.42 & 0.47 & 14.84 & 17.71 & 22.31 & 39.58 & 43.40 & 46.89 \\
        E1 & 18 & 0.35 & 0.42 & 0.48 & 11.09 & 15.93 & 19.82 & 31.69 & 36.03 & 44.85 \\
        E2 & 21 & 0.34 & 0.39 & 0.44 & 10.18 & 12.38 & 14.85 & 29.19 & 30.89 & 35.94 \\
        W1 & 10 & 0.39 & 0.40 & 0.42 & 18.77 & 23.97 & 26.44 & 46.04 & 54.96 & 66.55 \\
        W2 & 10 & 0.35 & 0.39 & 0.45 & 16.33 & 20.47 & 23.50 & 44.51 & 52.20 & 54.84 \\
        S & 73 & 0.24 & 0.30 & 0.35 & 5.99 & 7.73 & 9.16 & 20.81 & 24.51 & 31.15 \\
        \hline
        Other spaxels & 395 & 0.17 & 0.25 & 0.34 & 5.11 & 8.04 & 12.61 & 24.83 & 32.79 & 44.52 \\
        \hline
    \end{tabular}
    \label{tab:summary_table}
\end{table*}

\end{appendix} 

\end{document}